\documentclass[11pt,letterpaper]{article}

\usepackage[margin=1in]{geometry}
\usepackage[T1]{fontenc}
\usepackage[utf8]{inputenc}
\usepackage[english]{babel}
\usepackage{lmodern}
\usepackage{amsmath,amssymb,amsthm}
\usepackage{enumitem}
\usepackage{bm}
\usepackage{xcolor}
\usepackage[cal=boondoxo]{mathalfa}
\usepackage{graphicx}
\usepackage{booktabs}
\usepackage{array}
\usepackage{float}
\usepackage{algorithm}
\usepackage{algpseudocode}
\usepackage[font=scriptsize]{caption}
\usepackage[authoryear,round]{natbib}
\usepackage[hidelinks]{hyperref}
\usepackage{bookmark}

\renewcommand{\arraystretch}{1.08}
\newenvironment{keywords}{\par\smallskip\noindent\small\textbf{Keywords: }\ignorespaces}{\par\medskip}

\title{Joint Bayesian Network-informed Functional Inference for Highly Correlated Functional Variables}
\author{%
  Mohamed Salem$^1$, Mengkun Chen$^1$, Inyoung Kim$^{1*}$,\\
  Inuk Song$^2$, Tae-Ho Lee$^2$\\[0.7em]
  \small 1. Department of Statistics, Virginia Tech, Blacksburg, VA 24061, USA.\\
  \small 2. Department of Psychology, Virginia Tech, Blacksburg, VA 24061, USA.\\[0.3em]
  \small $^{*}$\href{mailto:inyoungk@vt.edu}{inyoungk@vt.edu}%
}
\date{}

\begin{document}
\label{firstpage}
\maketitle

\begin{abstract}
Identifying informative functional subdomains and relevant
functional predictors is challenging when high-dimensional
functional covariates are strongly correlated and their
associations with a response are nonlinear and nonadditive.
Motivated by resting-state functional magnetic resonance 
imaging (fMRI) studies of autism spectrum disorder (ASD), we propose
a semiparametric joint functional kernel graphical model that
accommodates nonlinear and nonadditive functional effects
while incorporating network dependence among functional
predictors. Based on this model, we develop a unified inferential
framework for functional subdomain selection, network-informed
variable selection, and global functional association
assessment. Functional subdomains are represented by unknown contiguous intervals, while dependence among predictor selection indicators is incorporated through an Ising graphical model with empirical external-field parameters estimated using an auxiliary variational Bayes procedure. A global binary indicator is introduced to assess the presence of an overall functional association. A joint Markov chain Monte Carlo algorithm enables simultaneous inference while propagating uncertainty across the three inferential tasks. The proposed kernel-based formulation accommodates interactions among functional predictors without requiring prespecified basis expansions of functional regression coefficients. Under appropriate regularity conditions, we establish posterior dimensionality control, posterior contraction, and joint selection consistency under both sparsity-inducing and response-dependent VB-informed Ising priors. We demonstrate the advantages of the proposed method through simulation studies and an application to resting-state fMRI data from an ASD study.
\end{abstract}

\begin{keywords}
Association testing; Functional data analysis; Functional subdomain
selection; Ising graphical model; Kernel machine regression;
Network-informed variable selection
\end{keywords}

\section{Introduction}\label{int}

Variable selection in high-dimensional functional regression has received considerable attention \citep{Aneiros2022, zhangkongzhu2022, shi2022, mahzarnia2022, boschi2025, Yue2026}. Many existing approaches rely on functional linear or additive models with sparsity-inducing penalties on basis coefficients or finite-dimensional representations. Although these methods account for within-function dependence, they generally do not explicitly incorporate dependence among functional predictors into the selection process.
 Functional subdomain selection has also received increasing attention, including random forest-based interval selection \citep{servien2024} and Bayesian functional region selection using structured Ising priors \citep{zhu2025}. However, relatively limited attention has been devoted to joint functional subdomain and predictor selection that explicitly accounts for dependence among functional predictors, particularly when their associations with the response are nonlinear and nonadditive.

These challenges arise in functional magnetic resonance imaging (fMRI) studies of autism spectrum disorder (ASD), where measurements from multiple brain regions exhibit temporal and cross-regional dependence \citep{functionalconnectivity_paper, functionalconnectivity2_paper}. Identifying brain regions and functional subdomains associated with clinical outcomes is important for understanding ASD-related characteristics. Functional subdomain and predictor selection are interdependent, as the informativeness of each may depend on the other. Sequential selection may therefore overlook conditional associations and interactions while failing to fully propagate selection uncertainty.

These considerations motivate a joint inferential framework
in which functional subdomains, relevant functional
predictors, and the presence of an overall functional
association are inferred simultaneously.

\subsection{Our Contribution}
We propose a semiparametric joint functional kernel graphical model that accommodates nonlinear and nonadditive associations between correlated functional predictors and a scalar response without requiring prespecified basis expansions of functional regression coefficients. Building on this model, we develop the Bayesian Functional Graph Inferential Method (BFGIM), a unified framework for functional subdomain selection, network-informed functional predictor selection, and global functional association assessment. For subdomain selection, we represent the informative portion of each selected predictor by an unknown contiguous interval. For predictor selection, we incorporate dependence among binary selection indicators through an Ising graphical model \citep{fang16}, whose empirical external-field parameters are estimated through an auxiliary variational Bayes procedure using functional association measures and network dependence. For global association assessment, a binary indicator distinguishes a model containing both scalar and functional effects from a null model containing only scalar effects and observation noise. A joint Markov chain Monte Carlo algorithm simultaneously infers functional subdomains, predictor selection indicators, model parameters, and the global association indicator, thereby propagating uncertainty across the three inferential tasks. We also establish posterior dimensionality control, posterior contraction, and joint selection consistency under sparsity-inducing Ising priors and extend these results to response-dependent VB-informed Ising priors under additional regularity and dimensional growth conditions.
The remainder of this paper is organized as follows. Section 2 introduces the proposed model. Sections 3 and 4 describe the prior specifications and the auxiliary variational Bayes procedure, respectively. Section 5 presents the likelihood and posterior distributions, while Section 6 develops the joint inferential framework and summarizes its theoretical properties. Section 7 describes the computational algorithm. Sections 8 and 9 present simulation studies and an application to fMRI data from an ASD study, respectively. Section 10 concludes with a discussion and future research directions. Additional methodological details and theoretical proofs are provided in the Appendices.

\section{Problem Setup}\label{L0}

Let $y_i$ and $X_i^{(p)}(t)$ denote the continuous response and $p$th functional predictor for subject $i$, $i=1,\ldots,N$, $p=1,\ldots,P$, on a common domain $\mathcal T$. For each $p$, subjects share a grid of $T_p$ time points. Write $\mathbf X_i=(X_i^{(1)},\ldots,X_i^{(P)})$, $\mathbf X=(\mathbf X_1,\ldots,\mathbf X_N)$, and $\mathbf X^{(p)}=(X_1^{(p)},\ldots,X_N^{(p)})$. Let $\underline{\mathbf y}=(y_1,\ldots,y_N)^T$, $\mathbf Z=(\mathbf z_1,\ldots,\mathbf z_N)^T\in\mathbb R^{N\times S}$ be the scalar design matrix (including a constant column when an intercept is fitted), and $\boldsymbol\beta\in\mathbb R^S$ its coefficient vector.

Our objective is to jointly identify relevant functional
predictors, their informative functional subdomains, and
the presence of an overall functional association with the
response, while accounting for scalar covariates and the
network dependence among functional predictors.

\subsection{Semiparametric Joint Functional Kernel Graphical Model}

We propose a semiparametric joint functional kernel
graphical model that accommodates nonlinear and nonadditive
associations between correlated functional predictors and
a scalar response.

Let $\boldsymbol\xi=(\xi_1,\ldots,\xi_P)^T$ denote binary predictor inclusion indicators and $\mathcal A=\{[a_p,b_p]:p=1,\ldots,P\}$ the candidate informative subdomains, with $[a_p,b_p]\subseteq\mathcal T$. Define $X_{i,\boldsymbol\xi,\mathcal A}^{(p)}(t)=\xi_p X_i^{(p)}(t)\mathbf 1\{t\in[a_p,b_p]\}$, where $\mathbf 1\{\cdot\}$ is the indicator function. Let $\mathbf X_{i,\boldsymbol\xi,\mathcal A}$ collect these inputs for subject $i$ and $\mathbf X_{\boldsymbol\xi,\mathcal A}$ across subjects.

In addition to the predictor-specific selection indicators,
we introduce a global binary indicator
$\zeta\in\{0,1\}$, where $\zeta=1$ indicates the presence
of a functional regression component and $\zeta=0$
indicates its absence. This approach is motivated by
\citet{TGP-LLM}, who introduce latent indicators to
allow transitions between a flexible Gaussian process
and its limiting linear model. We adapt this idea
to global functional association assessment by
allowing the functional regression component to
be replaced by an identically zero function, while
retaining the scalar regression component, if present.

Our semiparametric joint functional regression model is then
\begin{equation}\label{eq:mod01}
\underline{\mathbf y}
=
\mathbf Z\boldsymbol\beta
+
\zeta\mathbf h(\mathbf X_{\boldsymbol\xi,\mathcal A})
+
\boldsymbol\epsilon,
\end{equation}
where $\boldsymbol\epsilon$ denotes a vector of independent
zero-mean Gaussian observation errors, with a
model-specific variance defined below. 

Here, $h:\{L^2(\mathcal T)\}^{P}\to\mathbb R$ is an
unknown functional regression function, and
$\mathbf h(\mathbf X_{\boldsymbol\xi,\mathcal A})$
denotes its evaluations across the $N$ subjects.
The functional regression component is modeled using
a Gaussian process with a functional input kernel determined by
$\boldsymbol\xi$ and $\mathcal A$.

The global indicator $\zeta$ determines whether the
functional component is present, whereas
$\boldsymbol\xi$ and $\mathcal A$ determine which
functional predictors and subdomains contribute to
that component when it is present. Under $\zeta=1$,
we restrict attention to nonempty functional predictor
configurations, such that $\sum_{p=1}^{P}\xi_p>0$.

\subsection{Functional Subdomains and Functional-Input Kernel}

To quantify the similarity between two functional
trajectories over a candidate subdomain, we define the
normalized squared functional distance
\begin{equation}\label{eq:bmim_continuous_distance}
D_p(X_i^{(p)},X_{i'}^{(p)};[a_p,b_p])
=
\frac{1}{b_p-a_p}
\int_{a_p}^{b_p}
\left\{
X_{i,\mathrm{std}}^{(p)}(t)
-
X_{i',\mathrm{std}}^{(p)}(t)
\right\}^{2}\,\mathrm dt,
\end{equation}
where $X_{i,\mathrm{std}}^{(p)}(t)$ is the standardized functional measurement. and predictor $p$. The normalization by the interval length ensures that the distance represents the average squared difference over the selected functional subdomain, rather than its accumulated squared difference. In computation, $A_p=[s_p,e_p]$, $1\leq s_p\leq e_p\leq T_p$, denotes an inclusive interval of observation indices with length $\ell_p=e_p-s_p+1$. For equally spaced observations, it represents the corresponding equal-width sampling cells. Standardization is performed at each observation point across subjects using the complete trajectories before selection. The discrete counterpart of \eqref{eq:bmim_continuous_distance} is
\begin{equation}\label{eq:bmim_distance}
D_{p,ii'}(A_p)
=
\frac{1}{\ell_p}
\sum_{j=s_p}^{e_p}
\left\{
X_{i,\mathrm{std}}^{(p)}(t_{p,j})
-
X_{i',\mathrm{std}}^{(p)}(t_{p,j})
\right\}^{2}.
\end{equation}
For equally spaced observations, this is a normalized
equal-weight quadrature of the continuous distance and
also permits single-observation intervals.

The functional-input radial basis function kernel is
defined by
\begin{equation}\label{eq:mod02k1}
k(\mathbf X_i,\mathbf X_{i'};
\boldsymbol\xi,\mathcal A,d)
=
\exp\left\{
-\frac{1}{d}
\sum_{p=1}^{P}
\xi_p D_p
(X_i^{(p)},X_{i'}^{(p)};[a_p,b_p])
\right\},
\qquad d>0,
\end{equation}
where $d$ is the kernel length-scale parameter.

Let $\mathbf D_p(A_p)$ denote the $N\times N$
matrix with entries given by
\eqref{eq:bmim_distance}. The total selected distance
matrix is
$\mathbf D_{\boldsymbol\xi,\mathcal A} = \sum_{p=1}^{P}\xi_p\mathbf D_p(A_p)$.
Here and subsequently, $\mathcal A$ denotes the
collection of corresponding discrete functional intervals
when referring to numerical computation. The resulting functional-input Gram matrix is
$\mathbf K_{\boldsymbol\xi,\mathcal A}(d)$, with
$(i,i')$th entry
$[\mathbf K_{\boldsymbol\xi,\mathcal A}(d)]_{ii'} = \exp\left\{ -\frac{ [\mathbf D_{\boldsymbol\xi,\mathcal A}]_{ii'} }{d} \right\}$. For fixed admissible $(\boldsymbol\xi,\mathcal A)$, the discrete kernel is positive semidefinite, being a Gaussian radial basis function kernel on concatenated, appropriately scaled selected measurements. It accommodates nonlinear and nonadditive effects without prespecified functional coefficient bases.

\subsection{Network-Informed Functional Predictor Selection}

To incorporate dependence among functional predictor
selection indicators, we consider a specified undirected
graph $G=(V,E)$, where $V=\{1,\ldots,P\}$ denotes the
set of functional predictors and $E$ denotes the set
of edges between predictors. Let $\boldsymbol\Omega=(\omega_{pl})$ be a symmetric
$P\times P$ interaction matrix with zero diagonal,
where $\omega_{pl}=0$ for pairs of nodes that are not connected in $G$. Define the transformed selection indicators
$\widetilde\xi_p=2\xi_p-1\in\{-1,1\},$
and let
$\widetilde{\boldsymbol\xi}
=(\widetilde\xi_1,\ldots,\widetilde\xi_P)^T$. Following \citet{fang16}, we incorporate network
dependence through the {zero-external-field} Ising
distribution
\begin{equation}\label{eq:ising_prior}
p_{\mathrm{Ising}}
(\boldsymbol\xi\mid\boldsymbol\Omega)
\propto
\exp\left\{
\sum_{p<l}
\omega_{pl}\widetilde\xi_p\widetilde\xi_l
\right\}\; =
\exp\left\{
\frac{1}{2}
\widetilde{\boldsymbol\xi}^{T}
\boldsymbol\Omega
\widetilde{\boldsymbol\xi}
\right\}.
\end{equation}

Positive (negative) interaction weights favor identical (different) selection states for connected predictors. The matrix is specified from scientific knowledge or estimated from the functional predictors and held fixed during inference. Section~\ref{NIFP} extends this prior with empirical inclusion weights.

\subsection{Functional-input Gaussian Process Representation and Global Functional Association}

For probabilistic inference, our functional
regression component in model (\ref{eq:mod01}) can be represented using functional-input Gaussian
process regression ($f$-GPR) \citep{Sung2022}.
Conditional on the node-selection indicators,
functional subdomains, and kernel length scale, we
specify
$h\mid\boldsymbol\xi,\mathcal A,d,\tau^2 \sim \mathcal{GP}(0,\tau^2 k)$,
where $k$ is the functional-input kernel defined in
\eqref{eq:mod02k1} and $\tau^2>0$ is the signal
variance.
At the observed functional inputs, this gives
$\mathbf h(\mathbf X_{\boldsymbol\xi,\mathcal A}) \mid\boldsymbol\xi,\mathcal A,d,\tau^2 \sim N_N\left( \mathbf 0, \tau^2\mathbf K_{\boldsymbol\xi,\mathcal A}(d) \right)$.

To assess global functional association after accounting
for scalar covariates, we consider the two models
\begin{equation*}
\begin{aligned}
\zeta=0:\quad
\underline{\mathbf y}
&=\mathbf Z\boldsymbol\beta
+\boldsymbol\epsilon_0,
&
\boldsymbol\epsilon_0
&\sim N_N(\mathbf 0,\sigma_0^2\mathbf I_N),
\\
\zeta=1:\quad
\underline{\mathbf y}
&=\mathbf Z\boldsymbol\beta
+\mathbf h(\mathbf X_{\boldsymbol\xi,\mathcal A})
+\boldsymbol\epsilon_1,
&
\boldsymbol\epsilon_1
&\sim N_N(\mathbf 0,\tau^2g\mathbf I_N).
\end{aligned}
\end{equation*}

Here, $\sigma_0^2>0$ is the null error variance and $g>0$ the alternative noise-to-signal variance ratio (nugget, see \cite{gramacy2020surrogates}). Integrating $f$-GP, independent of the observation errors, gives
\begin{equation}\label{eq:bmim_conditional_models}
\begin{aligned}
\underline{\mathbf y}
\mid\zeta=0,\boldsymbol\beta,\sigma_0^2
&\sim
N_N\left(
\mathbf Z\boldsymbol\beta,
\sigma_0^2\mathbf I_N
\right),
\\
\underline{\mathbf y}
\mid\zeta=1,\boldsymbol\beta,\boldsymbol\xi,
\mathcal A,d,g,\tau^2
&\sim
N_N\left(
\mathbf Z\boldsymbol\beta,
\tau^2\mathbf C_{\boldsymbol\xi,\mathcal A}(d,g)
\right),
\end{aligned}
\end{equation}
where \(\mathbf C_{\boldsymbol\xi,\mathcal A}(d,g) = \mathbf K_{\boldsymbol\xi,\mathcal A}(d) + g\mathbf I_N.\) The distinct null variance $\sigma_0^2$ avoids a
nonidentifiable decomposition into {$\tau^2$}
and {$g$} when the $f$-GP is absent.

The global indicator is assigned the Bernoulli prior \(\zeta\sim\operatorname{Bernoulli}(\pi_\zeta), \qquad 0<\pi_\zeta<1.\)

We assign conjugate Gaussian priors to the scalar
regression coefficients, with covariance proportional
to the model-specific observation-error variance:
\begin{equation}\label{eq:bmim_beta_prior}
\boldsymbol\beta
\mid\zeta=0,\sigma_0^2
\sim
N_S(\boldsymbol\beta_0,\sigma_0^2\mathbf B_0),\qquad \boldsymbol\beta
\mid\zeta=1,\tau^2,g
\sim
N_S(\boldsymbol\beta_0,\tau^2g\mathbf B_0),
\end{equation}
where $\boldsymbol\beta_0\in\mathbb R^S$ is a fixed
prior mean and $\mathbf B_0$ is a fixed positive
definite $S\times S$ matrix. Conditional on the selection indicators, functional
subdomains, and covariance parameters, the scalar
regression coefficients, observation errors, and
$f$-GP are mutually independent
under the alternative model.

\section{Prior Specification}\label{L1}

\subsection{Functional Subdomain Prior}

For each functional predictor $p$, let $A_p=[s_p,e_p]$
with length $\ell_p=e_p-s_p+1$, subject to
$\ell_{\min}\leq\ell_p\leq\min(T_p,L_{\max})$ and $1\leq s_p\leq T_p-\ell_p+1$,
where $\ell_{\min}$ and $L_{\max}$ are prespecified minimum
and maximum interval lengths. Let
$\mathcal L_p=\{\ell_{\min},\ldots,\min(T_p,L_{\max})\}$.
Assigning discrete uniform priors to the interval length
and, conditional on the length, the starting index yields
$p(A_p) = \frac{1}{ |\mathcal L_p|(T_p-\ell_p+1) }$,
for admissible intervals and zero otherwise. Assuming prior
independence across intervals,
$p(\mathcal A)=\prod_{p=1}^{P}p(A_p)$.
Intervals associated with excluded predictors are retained
as auxiliary variables and do not contribute to the
likelihood. Further details are provided in Appendix A.

\subsection{Network-Informed Functional Predictor Prior}\label{NIFP}

To augment the Ising prior in \eqref{eq:ising_prior} with predictor-specific
association information, let $\widehat{\mathbf r}=(r_1,\ldots,r_P)^T$,
where $r_p\in(0,1)$ is an empirical inclusion weight obtained from the
auxiliary variational Bayes approximation based on marginal functional
association measures (Section \ref{VE}). The network-informed prior is
\begin{equation*}
p_{\mathrm{node}}
(\boldsymbol\xi\mid
\widehat{\mathbf r},\boldsymbol\Omega)\; \propto
\exp\left\{
\frac{1}{2}
\widetilde{\boldsymbol\xi}^{T}
\boldsymbol\Omega
\widetilde{\boldsymbol\xi}
\right\}
\prod_{p=1}^{P}
r_p^{\xi_p}(1-r_p)^{1-\xi_p}
\mathbf 1\left\{
\sum_{p=1}^{P}\xi_p>0
\right\}.
\end{equation*}
Defining the empirical external-field parameters as
$q_p^{\mathrm{EB}}=\frac12\log\{r_p/(1-r_p)\}$, $p=1,\ldots,P$,
with $\mathbf q^{\mathrm{EB}}=(q_1^{\mathrm{EB}},\ldots,q_P^{\mathrm{EB}})^T$,
and using $\widetilde\xi_p=2\xi_p-1$, we equivalently obtain
\begin{equation}\label{eq:bmim_node_prior}
p_{\mathrm{node}}
(\boldsymbol\xi\mid
\widehat{\mathbf r},\boldsymbol\Omega)
\propto
\exp\left\{
(\mathbf q^{\mathrm{EB}})^T
\widetilde{\boldsymbol\xi}
+
\frac{1}{2}
\widetilde{\boldsymbol\xi}^{T}
\boldsymbol\Omega
\widetilde{\boldsymbol\xi}
\right\}
\mathbf 1\left\{
\sum_{p=1}^{P}\xi_p>0
\right\},
\end{equation}
The external fields encode predictor-specific inclusion preferences, whereas
$\boldsymbol\Omega$ encodes dependence among selection indicators.
The weights may facilitate posterior exploration in highly correlated settings,
but are not generally equal to marginal prior inclusion probabilities.
Because the fields are estimated from the observed response before sampling
and held fixed without propagating their estimation uncertainty, this is an
empirical-Bayes prior specification.

\subsection{Functional-input Gaussian Process Parameter Priors}

For independent covariance parameter priors, let $\mathbf D_{\mathrm{full}}=\sum_{p=1}^{P}\mathbf D_p([1,T_p])$
denote the full-domain distance matrix and define
$s_D = \operatorname{median} \left\{ [\mathbf D_{\mathrm{full}}]_{ii'}: i<i',\ [\mathbf D_{\mathrm{full}}]_{ii'}>0 \right\}$,
with $s_D=1$ if no positive distances exist, fixed throughout sampling. Following \citet{gramacy_bayesian_2008}, we specify
$d/s_D\sim\frac12 G(1,20)+\frac12 G(10,10)$ and $g\sim G(1,1)$,
where $G(a,r)$ denotes the gamma distribution with shape $a$ and rate $r$.
The independent variance priors are
$\tau^2\sim IG(a_\tau,r_\tau)$ and $\sigma_0^2\sim IG(a_0,r_0)$,
where $IG(a,r)$ denotes the inverse-gamma distribution with shape $a$ and scale $r$ (Appendix A).
The defaults are $a_\tau=a_0=2$, $r_\tau=r_0=1$,
$\boldsymbol\beta_0=\mathbf 0$, and $\mathbf B_0=100\mathbf I_S$
for the coefficient prior in \eqref{eq:bmim_beta_prior}.

\subsection{Joint Prior Specification}

Let $\boldsymbol\theta=(\boldsymbol\xi,\mathcal A,d,g,\tau^2,\sigma_0^2)$.
Conditional on the inputs, scalar design, network and fixed empirical fields, the joint prior (suppressing conditioning on $\widehat{\mathbf r},\boldsymbol\Omega$) is
\begin{equation}\label{eq:bmim_complete_prior}
p(\zeta,\boldsymbol\theta,\boldsymbol\beta)=p(\zeta)p_{\mathrm{node}}(\boldsymbol\xi)p(\mathcal A)p_{\mathrm{cov}}p(\boldsymbol\beta\mid\zeta,\tau^2,g,\sigma_0^2),
\end{equation}
where $p_{\mathrm{cov}}=p(d)p(g)p(\tau^2)p(\sigma_0^2)$, $p(\zeta)=\pi_\zeta^\zeta(1-\pi_\zeta)^{1-\zeta}$ and the
coefficient prior is given by \eqref{eq:bmim_beta_prior}.
Under $\zeta=0$, functional parameters (including nonempty node configurations) are auxiliary; under $\zeta=1$, $\sigma_0^2$ is auxiliary. Their normalized priors maintain a common parameter dimension. Without scalar covariates, omit the coefficient prior; without global association assessment, fix $\zeta=1$ (Appendix A).

\section{Variational Bayes for Empirical Prior Specification}
\label{L2_VI}

\subsection{Auxiliary Prior for \texorpdfstring{$\xi$}{xi}}

To estimate the empirical external-field parameters, we construct an
auxiliary model based on marginal associations between
the functional predictors and the response. For each functional predictor $p$, let
$\mathbf X^{(p)}(t) = (X_1^{(p)}(t),\ldots,X_N^{(p)}(t))^T$
denote the cross-subject functional measurements at
time $t$. Let $\mathcal G$ denote a nonnegative
measure of statistical association. For $\mathcal T=[t_{\min},t_{\max}]$, we define the
functional association {measure}
$u_p = \frac{1}{t_{\max}-t_{\min}} \int_{\mathcal T} \mathcal G \left\{ \underline{\mathbf y}, \mathbf X^{(p)}(t);\mathbf Z \right\} \,\mathrm dt$.

For equally spaced functional measurements, the
corresponding discrete approximation is
$u_p = \frac{1}{T_p} \sum_{j=1}^{T_p} \mathcal G \left\{ \underline{\mathbf y}, \mathbf X^{(p)}(t_{p,j});\mathbf Z \right\}$. In the absence of scalar covariates, our default
association measure is squared Pearson correlation:
$\mathcal G \left\{ \underline{\mathbf y},\mathbf X^{(p)}(t) \right\} = \operatorname{Cor}^{2} \left\{ \underline{\mathbf y},\mathbf X^{(p)}(t) \right\}$.

When scalar covariates are present, let
$\mathbf M_Z$ denote the orthogonal projection
onto the complement of the column space of the
scalar design matrix, including an intercept.
For a full-column-rank design,
$\mathbf M_Z = \mathbf I_N - \mathbf Z(\mathbf Z^T\mathbf Z)^{-1}\mathbf Z^T.$
We use squared partial correlation as the default
association measure:
$\mathcal G \left\{ \underline{\mathbf y}, \mathbf X^{(p)}(t);\mathbf Z \right\}\; = \operatorname{Cor}^{2} \left\{ \mathbf M_Z\underline{\mathbf y}, \mathbf M_Z\mathbf X^{(p)}(t) \right\}$.

The scalar adjustment described here is used
exclusively to construct the auxiliary association
{measures}. The response and functional inputs
entering the main Gaussian process likelihood
are not residualized.

Let $\mathbf u=(u_1,\ldots,u_P)^T$ denote the
vector of association measures. These measures are
computed over the complete functional domain before
posterior inference and remain fixed throughout
the Markov chain. We fit a two-component Gaussian mixture to
$\mathbf u$, \(f_{\mathrm{mix}}(u) = \lambda_-\phi(u;\mu_-,v_-) + \lambda_+\phi(u;\mu_+,v_+),\)
where $\phi(\cdot;\mu,v)$ denotes the Gaussian
density with mean $\mu$ and variance $v$,
$\mu_-\leq\mu_+$, and $\lambda_-+\lambda_+=1$.

Using the estimated mixture parameters, we define
working evidence functions for predictor inclusion
($\xi_p=1$) and exclusion ($\xi_p=0$) as
$L_+(u_p)=\phi(u_p;\widehat\mu_+,\widehat v_+)$
and $L_-(u_p)=2\phi(u_p;0,\widehat v_-)$, respectively.
The latter corresponds to a half-normal density,
reflecting the nonnegative nature of the association
measures. These functions serve as approximations
rather than exact sampling densities for $\mathbf u$. Combining the association measures with the Ising
graphical distribution, we define the auxiliary
distribution
\begin{equation}\label{eq:mod18}
P_{\mathrm{aux}}
(\widetilde{\boldsymbol\xi}\mid\mathbf u)\; \propto
\prod_{p=1}^{P}
L_+(u_p)^{\xi_p}
L_-(u_p)^{1-\xi_p}\; \times
\exp\left\{
\frac12
\widetilde{\boldsymbol\xi}^{T}
\boldsymbol\Omega_{\mathrm{VB}}
\widetilde{\boldsymbol\xi}
\right\},
\end{equation}
where $\boldsymbol\Omega_{\mathrm{VB}}$ is the
interaction matrix used in the auxiliary model.
It shares the network structure of
$\boldsymbol\Omega$, although the interaction
weights may be scaled differently.

\subsection{Variational Estimation of External-Field Parameters}\label{VE}

To approximate the marginal inclusion probabilities
under \eqref{eq:mod18}, we consider the mean-field
variational distribution \(Q(\widetilde{\boldsymbol\xi}) = \prod_{p=1}^{P}Q_p(\widetilde\xi_p),\)
obtained by minimizing the Kullback--Leibler
divergence
$\operatorname{KL}\{Q(\widetilde{\boldsymbol\xi})\,\Vert\,P_{\mathrm{aux}}(\widetilde{\boldsymbol\xi}\mid\mathbf u)\}$.

Let $m_p=E_Q(\widetilde\xi_p)$ denote the
variational mean of the transformed selection
indicator. Since $\widetilde\xi_p\in\{-1,+1\}$,
we have
$Q_p(\widetilde\xi_p=+1)=\frac{1+m_p}{2}$, $Q_p(\widetilde\xi_p=-1)=\frac{1-m_p}{2}$. Define the predictor-specific log evidence ratio \(\Delta_p = \log\left\{ \frac{L_+(u_p)}{L_-(u_p)} \right\}.\)

Minimizing the KL divergence with respect to
$Q_p$ while holding the remaining variational
factors fixed gives
$\log\left\{ \frac{Q_p^*(+1)}{Q_p^*(-1)} \right\} = \Delta_p+ 2\sum_{j\ne p} \omega_{pj}^{\mathrm{VB}}m_j$. Consequently, the coordinate-wise variational
update is
\begin{equation}\label{eq:mod20}
m_p^{(k+1)}
=
\tanh\left\{
\sum_{j\ne p}
\omega_{pj}^{\mathrm{VB}}
m_j^{(\mathrm{current})}
+
\frac12\Delta_p
\right\},
\end{equation}
where $\omega_{pj}^{\mathrm{VB}}$ denotes the
$(p,j)$th entry of $\boldsymbol\Omega_{\mathrm{VB}}$
and the superscript $\mathrm{current}$ denotes
the most recently available variational means. We initialize the variational means as
$m_p^{(0)}=\tanh(\Delta_p/2).$
Within each variational sweep, every coordinate
is updated once in random order using
\eqref{eq:mod20}. The updates are performed for
a prespecified number of sweeps.

If all functional association summaries are
identical, we set $\Delta_p=0$ for all $p$,
so that the auxiliary distribution contains
no predictor-specific association evidence.

Let $\widehat m_p$ denote the resulting
variational mean. The corresponding empirical inclusion weight
is obtained as \(r_p=\frac{1+\widehat m_p}{2},\)
with numerical truncation away from zero and one.

The empirical external-field parameters ({$q_{p}^{EB}$}) of the
main Ising prior are then obtained through
$q_p^{\mathrm{EB}}=\frac12\log\{r_p/(1-r_p)\}$ and held fixed
throughout posterior inference. Thus, the auxiliary variational approximation
incorporates marginal association information and
network dependence into the prior specification.
The resulting weights are distinct from the
posterior inclusion probabilities obtained under
the joint $f$-GP model. Alternatively, the inclusion weights may be
specified externally. Setting $r_p=1/2$ for all
$p$ recovers the network-informed prior without
empirical external fields.

\section{Joint Likelihood and Posterior Distributions}
\label{L2}

\subsection{Likelihood and Joint Posterior}

Integrating $\boldsymbol\beta$ under \eqref{eq:bmim_beta_prior}, define $\mathbf B_Z=\mathbf Z\mathbf B_0\mathbf Z^T$ and $\underline{\mathbf y}_0=\underline{\mathbf y}-\mathbf Z\boldsymbol\beta_0$. The covariance multipliers are
\begin{equation}\label{eq:bmim_integrated_covariances}
\mathbf C_0^*
=\mathbf I_N+\mathbf B_Z,\qquad \mathbf C_1^*(\boldsymbol\xi,\mathcal A,d,g)
=\mathbf K_{\boldsymbol\xi,\mathcal A}(d)
+g(\mathbf I_N+\mathbf B_Z),
\end{equation}
and the marginalized Gaussian models are
\begin{equation}\label{eq:bmim_marginal_gaussian_models}
\underline{\mathbf y}_0
\mid\zeta=0,\sigma_0^2
\sim N_N(\mathbf 0,\sigma_0^2\mathbf C_0^*),\qquad \underline{\mathbf y}_0
\mid\zeta=1,\boldsymbol\xi,\mathcal A,d,g,\tau^2
\sim N_N(\mathbf 0,\tau^2\mathbf C_1^*).
\end{equation}
Here, $\mathbf B_Z=\mathbf 0$ in the absence of
scalar covariates (see Appendix B).
Combining \eqref{eq:bmim_conditional_models} and \eqref{eq:bmim_complete_prior}, the joint posterior is
\begin{equation}\label{eq:joint_bmim_joint_eb}
\pi(\zeta,\boldsymbol\theta,\boldsymbol\beta\mid\underline{\mathbf y};\widehat{\mathbf r})
\propto p(\underline{\mathbf y}\mid\zeta,\boldsymbol\theta,\boldsymbol\beta)
 p(\zeta,\boldsymbol\theta,\boldsymbol\beta).
\end{equation}
For notational simplicity, conditioning on the functional
inputs, scalar design matrix, network structure, and fixed
hyperparameters is suppressed.

\subsection{Marginal Likelihoods and Posterior}
Let $\boldsymbol\vartheta=(\boldsymbol\xi,\mathcal A,d,g)$.
Define $Q_0=\underline{\mathbf y}_0^T
(\mathbf C_0^*)^{-1}\underline{\mathbf y}_0$
and $Q_1(\boldsymbol\vartheta)=\underline{\mathbf y}_0^T
(\mathbf C_1^*)^{-1}\underline{\mathbf y}_0$.
Integrating out the model-specific variance parameters
with respect to their inverse-gamma priors yields
\begin{equation}\label{eq:bmim_scalar_null_evidence}
m_0(\underline{\mathbf y})
=
\frac{\Gamma(a_0+N/2)r_0^{a_0}}
{\Gamma(a_0)(2\pi)^{N/2}}
|\mathbf C_0^*|^{-1/2}
\left(r_0+\frac{Q_0}{2}\right)^{-(a_0+N/2)}
\end{equation}
and
\begin{equation}\label{eq:bmim_alt_evidence}
m_1(\underline{\mathbf y}\mid\boldsymbol\vartheta)
=
\frac{\Gamma(a_\tau+N/2)r_\tau^{a_\tau}}
{\Gamma(a_\tau)(2\pi)^{N/2}}
|\mathbf C_1^*|^{-1/2}
\left\{r_\tau+\frac{Q_1(\boldsymbol\vartheta)}{2}
\right\}^{-(a_\tau+N/2)}.
\end{equation}
For updates under $\zeta=1$, the log marginal likelihood, up to a constant independent of $\boldsymbol\vartheta$, is
$\ell_m(\boldsymbol\vartheta) ={} -\frac12\log|\mathbf C_1^*|\; - \left(a_\tau+\frac N2\right) \log\left\{ r_\tau+\frac12Q_1(\boldsymbol\vartheta) \right\}$.
Model comparisons use the complete likelihoods \eqref{eq:bmim_scalar_null_evidence} and \eqref{eq:bmim_alt_evidence}; $m_0$ is evaluated once.
Define
$p_{\vartheta}(\boldsymbol\vartheta)=p_{\mathrm{node}}(\boldsymbol\xi\mid\widehat{\mathbf r},\boldsymbol\Omega)\,p(\mathcal A)p(d)p(g)$.
Integrating $\boldsymbol\beta,\tau^2,\sigma_0^2$ from \eqref{eq:joint_bmim_joint_eb} yields
\begin{equation}\label{eq:bmim_collapsed_posterior}
\pi
(\zeta,\boldsymbol\vartheta
\mid\underline{\mathbf y};
\widehat{\mathbf r})\; \propto
\left\{
\pi_\zeta
m_1(\underline{\mathbf y}\mid
\boldsymbol\vartheta)
\right\}^{\zeta}\; \times
\left\{
(1-\pi_\zeta)
m_0(\underline{\mathbf y})
\right\}^{1-\zeta}\; \times
p_{\vartheta}(\boldsymbol\vartheta).
\end{equation}
For $\zeta=1$, the conditional posterior is
$\pi (\boldsymbol\vartheta \mid\zeta=1,\underline{\mathbf y}; \widehat{\mathbf r})\; \propto m_1(\underline{\mathbf y}\mid \boldsymbol\vartheta) p_{\vartheta}(\boldsymbol\vartheta)$.
For $\zeta=0$, $\pi(\boldsymbol\vartheta\mid\zeta=0,\underline{\mathbf y};\widehat{\mathbf r})=p_{\vartheta}(\boldsymbol\vartheta)$.
Posterior sampling uses \eqref{eq:bmim_collapsed_posterior}, or its conditional version when $\zeta=1$ is fixed.

\subsection{Posterior Computation}
\label{L2_McMC}

Algorithm~\ref{alg1}  summarizes the MCMC updates, including joint node--interval proposals. The global indicator has a Bernoulli conditional posterior with log odds
$\Delta_\zeta(\boldsymbol\vartheta)=\log\left(\frac{\pi_\zeta}{1-\pi_\zeta}\right)+\log m_1(\underline{\mathbf y}\mid\boldsymbol\vartheta)-\log m_0(\underline{\mathbf y})$.
The active variance and optional scalar coefficients are subsequently sampled from their conditional posteriors; the inactive variance is sampled from its prior. Appendix C provides the proposal mechanisms and conditional distributions.

\section{Joint Posterior Inference and Functional
Association Assessment}\label{L3}

The joint posterior distribution in
\eqref{eq:bmim_collapsed_posterior} provides a unified
framework for identifying relevant functional predictors,
localizing their informative subdomains, and assessing
global functional association with the response.
Throughout this section, we suppress conditioning on
the functional inputs, scalar design matrix, specified
network interactions, and fixed empirical inclusion
weights for notational convenience.
Let $M$ denote the total number of retained posterior
samples after burn-in.
Appendix D provides detailed derivations and Monte Carlo estimators.

\subsection{Global Functional Association}

For $H_0:\zeta=0$ versus $H_1:\zeta=1$, let
$m_{\mathrm{GP}}(\underline{\mathbf y};\widehat{\mathbf r})$
be the integrated alternative-model likelihood obtained by averaging
$m_1(\underline{\mathbf y}\mid\boldsymbol\vartheta)$ over
$p_{\vartheta}(\boldsymbol\vartheta)$. Define the marginal likelihood ratio
$BF_{10}=m_{\mathrm{GP}}(\underline{\mathbf y};\widehat{\mathbf r})/
m_0(\underline{\mathbf y})$.
The posterior probability of global functional association beyond
scalar effects is
$q_{\mathrm{GP}}=\Pr(\zeta=1\mid\underline{\mathbf y})
=\pi_\zeta BF_{10}/(1-\pi_\zeta+\pi_\zeta BF_{10})$.
When the empirical external fields depend on the response,
$BF_{10}$ is interpreted as an empirical-Bayes marginal likelihood ratio. Rather than evaluating
the integrated likelihood directly, we estimate $q_{\mathrm{GP}}$ by
$\widehat q_{\mathrm{GP}}=M^{-1}\sum_{m=1}^{M}\zeta^{(m)}$.
This probability integrates uncertainty in predictor selection, subdomains,
and model parameters.

\subsection{Network-Informed Functional Predictor Selection}

Let $q_p^{\mathrm{GP}}=\Pr(\xi_p=1\mid\zeta=1,\underline{\mathbf y})$.
Because node indicators are auxiliary under $\zeta=0$, selection uses the
joint inclusion probability
\(q_p^{\mathrm{joint}}=\Pr(\zeta=1,\xi_p=1\mid\underline{\mathbf y})
=q_{\mathrm{GP}}q_p^{\mathrm{GP}}.\)
The joint probability is estimated by
$\widehat q_p^{\mathrm{joint}}=M^{-1}\sum_{m=1}^{M}\zeta^{(m)}\xi_p^{(m)}$,
which excludes auxiliary node indicators under the global null.
The conditional and joint probabilities coincide when $\zeta=1$ is fixed.

\subsection{Functional Subdomain Inference}

For $j=1,\ldots,T_p$, let
$q_{p,j}^{\mathrm{domain}}=\Pr(j\in A_p\mid\zeta=1,\xi_p=1,\underline{\mathbf y})$
and $q_{p,j}^{\mathrm{GP}}=q_p^{\mathrm{GP}}q_{p,j}^{\mathrm{domain}}$.
The joint node--time inclusion probability is
\begin{equation*}
q_{p,j}^{\mathrm{joint}}=\Pr(\zeta=1,\xi_p=1,j\in A_p\mid\underline{\mathbf y})
=q_{\mathrm{GP}}q_{p,j}^{\mathrm{GP}}=q_p^{\mathrm{joint}}q_{p,j}^{\mathrm{domain}}.
\end{equation*}
The corresponding estimator is
$\widehat q_{p,j}^{\mathrm{joint}}=M^{-1}\sum_{m=1}^{M}\zeta^{(m)}\xi_p^{(m)}\mathbf 1\{j\in A_p^{(m)}\}$.
This probability accounts for uncertainty across all three inferential tasks.
Although sampled intervals are contiguous, marginal probabilities may indicate
uncertainty across distinct portions of the domain.

\subsection{Theoretical Properties}

We establish posterior dimensionality control
(Theorem E.1), posterior contraction (Theorem E.2),
and selection consistency for functional predictors
(Theorem E.3), global functional association
(Theorem E.4), and functional subdomains
(Theorem E.5) under sparsity-inducing Ising priors
with uniformly bounded interaction row sums.

We further establish posterior effective dimensionality
control and contraction (Theorem E.6) and joint
selection consistency (Theorem E.7) under
response-dependent VB-informed Ising priors, without
requiring consistency of the auxiliary VB inclusion
probabilities. These results hold under
$P_N(1+B_N)=o(\log N)$, where $P_N$ is the number
of candidate functional predictors and
$B_N=\max_p\sum_{q\ne p}|\omega_{pq}|$,
and additional regularity conditions. Some of these results require
compact restrictions on the covariance parameter priors.

Under the respective selection consistency conditions,
the posterior concentrates on the true selection
configuration. Exact selection consistency requires
sufficient identifiability and is not guaranteed under
perfect redundancy among functional predictors.
All theoretical results, regularity conditions, and
detailed proofs are provided in Appendix E.

\section{Computational Algorithm}\label{BMIMalg}

Algorithm~\ref{alg1} summarizes BFGIM under the default
implementation, in which scalar regression coefficients and
model-specific variance parameters are integrated analytically
when updating functional parameters and the global association
indicator. 

\begin{algorithm}[!htbp]
\caption{Bayesian Functional Graph Inferential Method (BFGIM)}
\label{alg1}
\begingroup
\small
\renewcommand{\baselinestretch}{1}\selectfont
\begin{algorithmic}[1]

\Statex \textbf{Initialization}

\State Standardize the complete functional trajectories
and construct the scalar design matrix, if applicable,
as described in Section~\ref{L0}.

\State Specify the network interaction matrix,
prior hyperparameters, and admissible functional
interval lengths.

\State Compute the empirical inclusion weights
$\widehat{\mathbf r}$ using the auxiliary variational
approximation in Section~\ref{L2_VI}, or supply
prespecified inclusion weights.

\State Compute the full-domain distance scale $s_D$
as defined in the covariance parameter prior specification.

\State Construct the admissible interval priors
as specified in Section~3.1.

\State Initialize a nonempty node configuration
$\boldsymbol\xi$, functional intervals $\mathcal A$,
and covariance parameters $d,g$.

\State Construct the selected distance matrix
$\mathbf D_{\boldsymbol\xi,\mathcal A}$.

\State Initialize $\zeta$ if global association
assessment is performed; otherwise fix $\zeta=1$.

\Statex \textbf{Posterior sampling}
\Statex \textit{Equations (C.1)--(C.16) refer to Appendix C.}

\For{each MCMC iteration}

    \If{$\zeta=1$}

        \State Update $d$ using
        (C.1) or
        (C.2).

        \State Update $\log g$ using slice sampling
        with (C.3).

    \Else

        \State Sample $d$ and $g$ independently
        from their prior distributions.

    \EndIf

    \For{each of the prescribed interval updates}

        \State Select a functional predictor $p$
        uniformly at random.

        \If{$\zeta=1$ and $\xi_p=1$}

            \State Propose an interval $A_p^*$
            and accept it with probability
            (C.5).

        \Else

            \State Sample $A_p$ directly
            from its prior.

        \EndIf

        \State Update the corresponding distance
        matrices whenever the interval changes.

    \EndFor

    \For{each functional predictor $p$ in random order}

        \State Propose $\xi_p^*=1-\xi_p$
        and draw $A_p^*$ from its prior.

        \State Reject an empty configuration;
        otherwise apply the acceptance probability
        in (C.8).

        \State Update the distance matrices
        following an accepted proposal.

    \EndFor

    \State Reconstruct the total selected distance
    matrix as $\sum_{p=1}^{P}\xi_p\mathbf D_p(A_p)$.

    \If{global association assessment is performed}

        \State Sample $\zeta$ from its Bernoulli
        conditional posterior in
        (C.11).

    \EndIf

    \State Sample the active variance from
    (C.12) or
    (C.13),
    and sample the inactive variance from its prior.

    \State If coefficient samples are required,
    draw $\boldsymbol\beta$ using
    (C.15) or
    (C.16).

    \State Record the posterior sample.

\EndFor

\Statex \textbf{Posterior summaries}

\State Discard burn-in samples and assess
agreement among multiple Markov chains.

\State Estimate global, node-level, and
observation-level posterior inclusion probabilities
using the summaries in Section~\ref{L3}.

\State Apply the prespecified posterior
probability thresholds when binary selection
decisions are required.

\end{algorithmic}
\endgroup
\end{algorithm}

\subsection{Computational Complexity}

Let $T_{\mathrm{tot}}=\sum_{p=1}^{P}T_p$, $U$ denote the number of interval-only proposals per iteration, and $C_{dg}$ the number of likelihood evaluations for covariance parameter updates. Full-domain distance construction requires $O(N^2T_{\mathrm{tot}})$ operations. With maximum interval length $L_{\max}$, a conservative per-iteration bound is
$
O\big\{(P+U+C_{dg}+1)N^3+(P+U)N^2L_{\max}+P^3\big\}.
$
The terms correspond to dense GP likelihood evaluations, distance matrix updates, and dense Ising prior evaluations, respectively. Further details are provided in Appendix F.

\section{Simulation}\label{L5}

We evaluate BFGIM across its three inferential tasks:
functional subdomain selection, network-informed
functional predictor selection, and global functional
association assessment. We consider two simulation
settings involving linear and nonlinear functional
regression, respectively. Both settings involve
correlated functional predictors and informative
subdomains restricted to portions of the overall observed
trajectories.

The competing methods are Lasso and Fused Lasso
applied to discretized functional predictors;
Gaussian process (GP) regression on functional
principal component analysis (FPCA) scores \citep{neal1996bayesian};
and a functional linear model (FLM) using
B-spline basis representations
\citep{ramsay_introduction_2002}.

We assess functional predictor and subdomain
selection performance using the true positive
rate (TPR), false positive rate (FPR), positive
predictive value (PPV), and $F_1$ score.
Functional subdomain recovery is additionally
evaluated using intersection-over-union (IoU).
Definitions and handling of empty selections are provided in Appendix G.

{
For global functional association assessment, we report
the empirical true functional association detection
rate (TFADR) and false functional association detection
rate (FFADR). Functional association is detected when
the posterior inclusion probability of the alternative
model exceeds a prespecified threshold. The TFADR and
FFADR are defined as the proportions of simulation
replicates in which functional association is detected
under the alternative and null models, respectively.
}

\subsection{Simulation Settings}\label{L5_0}

We generate $N=200$ subjects, each with
$P\in\{10,30\}$ functional predictors observed
at $T=100$ time points. Under the alternative
hypothesis, three functional predictors are
active ($P^*=3$), each with an informative
subdomain corresponding to observation indices
$[61,80]$. The three active predictor indices
are sampled without replacement in each
simulation replicate. For each simulation setting and predictor
dimensionality, we generate 100 null and 100
alternative simulation replicates, yielding 800 datasets in total. The alternative experiments are paired across
the two simulation settings: the functional
predictors, active predictor identities, and
response-noise realizations are identical,
while the response-generating functions differ. Independent null datasets are generated for
each simulation setting.

\paragraph{Functional predictor generation}

To induce dependence among functional predictors, we generate a symmetric dissimilarity matrix $\mathbf D=(D_{pq})_{p,q=1}^{P}$, with independent entries for $p<q$: $D_{pq}\sim\mathrm{Gamma}(4.5,3.5)$ if $p,q\in\mathcal C$ and $D_{pq}\sim N(4.5,1.5^2)$ otherwise, with $D_{qp}=D_{pq}$ and $D_{pp}=0$. Here, $\mathcal C$ denotes the three designated predictors, corresponding to the active set under the alternative, and the Gamma distribution is parameterized by shape and rate.

The initial covariance matrix has entries $\widetilde C_{pq}=\tau\exp\{-(D_{pq}-\overline D)/(2s_D)\}$, where $\overline D$ and $s_D$ are the mean and standard deviation of the entries in $\mathbf D$, and $\tau=4$. This construction induces stronger correlations among designated predictors on average. After regularization when necessary to ensure positive definiteness, the resulting covariance matrix $\mathbf C_P$ is used to generate two $P$-dimensional functional prototypes for the core blocks, $\mathbf x_{j,\mathrm{prot}}(t)\sim\mathrm{MVN}(\mathbf 0,\mathbf C_P)$, $j=1,2$, independently across observation points conditional on $\mathbf C_P$.

Each trajectory consists of five blocks of 20 observation points: a preliminary block, two core blocks, and two appended blocks following the respective core blocks. Under the alternative, active predictors exhibit prototype-dependent variation in the core blocks, with membership determined by a Bernoulli$(0.5)$ draw except for two anchoring subjects. Deviations from the reference prototype extend into the appended blocks through geometrically decaying adjustments, while inactive predictors share a common reference prototype. Subject-specific Gaussian perturbations with variance $0.25$ and subject- and predictor-specific Gaussian random intercepts with variance one are incorporated. Under the null, trajectories are generated around common reference prototypes without alternative-specific prototype effects. Only observations within the informative subdomains contribute to the alternative response-generating functions. Further details are provided in Appendix G.

The network interaction matrix
$\boldsymbol\Omega$ is constructed empirically
from the observed functional predictors.
For $p\neq q$, its entries are given by
$\Omega_{pq} = \frac{0.4}{N} \sum_{i=1}^{N} \operatorname{Cor} \left( \mathbf X_i^{(p)}, \mathbf X_i^{(q)} \right)$,
where $\operatorname{Cor}(\cdot,\cdot)$ denotes
the Pearson correlation between the two
functional trajectories evaluated over their
observation points, and $\Omega_{pp}=0$. The network interaction matrix is held fixed
throughout posterior inference. Information
concerning the true active predictor set and
informative subdomains is not explicitly
supplied to its construction.

\paragraph{Functional projections}
Let $\mathcal C=\{p_1,p_2,p_3\}$, where
the active predictor indices are arranged
in ascending order, and let
\[
t_j=\frac{j-1}{T-1},
\qquad j=1,\ldots,T,
\]
denote the normalized functional observation
grid.

For each active predictor, we define a
functional coefficient using a truncated
Gaussian density,
\begin{equation*}
\begin{aligned}
\beta_{p_1}(t_j)
&=
\frac{0.30}{3}
\phi(t_j;0.675,0.03)
\mathbf 1\{61\leq j\leq80\},
\\
\beta_{p_2}(t_j)
&=
-\frac{0.25}{3}
\phi(t_j;0.700,0.05)
\mathbf 1\{61\leq j\leq80\},
\\
\beta_{p_3}(t_j)
&=
-\frac{0.40}{3}
\phi(t_j;0.725,0.03)
\mathbf 1\{61\leq j\leq80\},
\end{aligned}
\end{equation*}
where $\phi(t;\mu,s)$ denotes the Gaussian
density with mean $\mu$ and standard
deviation $s$.

For all $p\notin\mathcal C$, the functional
coefficient is identically zero.

The corresponding functional projections
are defined as
\[
u_{ik}
=
\sum_{j=1}^{T}
X_i^{(p_k)}(t_j)
\beta_{p_k}(t_j),
\qquad k=1,2,3.
\]

Since the functional coefficients vanish outside
observation indices $[61,80]$, the functional
projections depend exclusively on observations
within the three informative subdomains.

\paragraph{Case 1: Functional linear regression}

Under the alternative hypothesis, the response
is generated according to
$y_i = 100 + a_{1,P} \sum_{k=1}^{3}u_{ik} + \epsilon_i, \,\, \epsilon_i \overset{\mathrm{iid}}{\sim}N(0,1),$
where $a_{1,P}>0$ is a fixed signal amplitude
calibrated to control the signal-to-noise ratio.

\paragraph{Case 2: Nonlinear functional regression}
Let $z_{ik}=(u_{ik}-\mu_{Pk})/s_{Pk}$, $k=1,2,3$, where the centering and scaling constants are estimated from independent pilot simulations. Under the alternative, $y_i=100+a_{2,P}h(z_{i1},z_{i2},z_{i3})+\epsilon_i$, with $\epsilon_i\overset{\mathrm{iid}}{\sim}N(0,1)$ and
\[
h(z_{i1},z_{i2},z_{i3})=\sin(z_{i1})+\tfrac12 z_{i2}^2+\tanh(z_{i3})+\tfrac12 z_{i1}z_{i2}+\tfrac12 z_{i2}z_{i3}.
\]
The nonlinear response-generating function
incorporates a sinusoidal effect, a quadratic
effect, a saturating effect, and two pairwise
interaction effects. The interaction terms introduce nonadditivity
among functional predictors, while the nonlinear
main effects allow the response to exhibit
associations that may not be adequately
characterized by marginal linear correlations. 

Because the nonlinear response is constructed
exclusively from the functional projections
defined above,
the true active predictors and informative
subdomains have the same definitions as
in Case 1.

\paragraph{Signal-to-Noise Ratio Calibration}

For each simulation case and predictor dimensionality,
signal amplitudes are calibrated to a target signal-to-noise
ratio (SNR) of 4 using 30 independent pilot datasets.
The calibrated amplitudes and projection standardization
constants are held fixed across evaluation replicates
(see Appendix G).

\paragraph{Global null hypothesis}

Under the global null in both settings, $y_i=100+\epsilon_i$,
$\epsilon_i\overset{\mathrm{iid}}{\sim}N(0,1)$, independently of the
functional predictors; hence all predictors and observation points are
irrelevant. {The null and alternative replicates are used to
evaluate FFADR and TFADR, respectively.}

\paragraph{Posterior inference and selection criteria}
Following Section~\ref{L2} and Algorithm~\ref{alg1}, empirical external fields are estimated using squared Pearson correlations (Section~\ref{L2_VI}) and held fixed. We set the prior probability of global association to 0.5 and the maximum interval length to 20.

For each simulation replicate, posterior
inference is performed using four MCMC chains.
For $P=10$, each chain consists of 2,500
iterations, of which the first 500 are
discarded as burn-in. For $P=30$, each chain
consists of 6,000 iterations, of which
the first 1,000 are discarded as burn-in. Posterior inclusion probabilities are
estimated using the retained draws from
all four chains. Global functional association is declared when
\[
\widehat q_{\mathrm{GP}}
=
\widehat{\Pr}
(\zeta=1\mid\underline{\mathbf y})
>
0.5.
\]

Functional predictor and observation-level
selection are based on the corresponding
joint posterior inclusion probabilities,
also using a threshold of $0.5$. Consequently, functional predictors and
observation points are selected only when
their posterior inclusion probabilities
account for uncertainty concerning the
presence of the global functional component.

\paragraph{Implementation of competing methods}

All competing methods are fitted to the same datasets.
For $P=30$, the unrestricted regression
contains 390 functional basis coefficients,
in addition to the intercept, while only
200 subjects are available. The individual
regression coefficients are therefore not
jointly identifiable using ordinary least
squares. Consequently, results for FLM-BS(13)
are reported only for $P=10$.

Global functional association assessment
is reported for BFGIM only, since the competing
selection procedures do not implement a
directly comparable global association
decision rule.
FPCA-GP does not directly identify informative observation points.
Implementation details are provided in Appendix G.

\subsection{Simulation Results}\label{L5_1}

Table~\ref{tab:simulation_combined}
summarizes the simulation results under the
linear and nonlinear functional regression
settings for $N=200$ and $P\in\{10,30\}$.

\begin{table}[H]
\centering
\caption{Simulation performance under Case 1 (functional linear regression)
and Case 2 (nonlinear functional regression) with $N=200$,
$P\in\{10,30\}$, and target SNR of 4.}
\label{tab:simulation_combined}
\small
\setlength{\tabcolsep}{3pt}
\renewcommand{\arraystretch}{0.95}
\resizebox{\textwidth}{!}{%
\begin{tabular}{@{}l*{5}{cc}@{}}
\toprule
& \multicolumn{2}{c}{BFGIM} & \multicolumn{2}{c}{Fused Lasso}
& \multicolumn{2}{c}{Lasso} & \multicolumn{2}{c}{FPCA-GP}
& \multicolumn{2}{c}{FLM-BS(13)} \\
\cmidrule(lr){2-3}\cmidrule(lr){4-5}\cmidrule(lr){6-7}
\cmidrule(lr){8-9}\cmidrule(lr){10-11}
Metric & $P=10$ & $P=30$ & $P=10$ & $P=30$ & $P=10$ & $P=30$
& $P=10$ & $P=30$ & $P=10$ & $P=30$ \\
\midrule
\multicolumn{11}{@{}l}{\textbf{Panel A: Case 1 (functional linear regression)}} \\
\addlinespace[2pt]
\multicolumn{11}{@{}l}{\textit{Domain selection}} \\
TPR & 0.126 & 0.170 & \textbf{0.337} & \textbf{0.312} & 0.110 & 0.108 & -- & -- & 0.248 & -- \\
FPR & \textbf{0.0052} & \textbf{0.0025} & 0.1117 & 0.0549 & 0.0348 & 0.0128 & -- & -- & 0.1612 & -- \\
PPV & \textbf{0.594} & \textbf{0.566} & 0.174 & 0.123 & 0.187 & 0.172 & -- & -- & 0.088 & -- \\
$F_1$ & 0.197 & \textbf{0.253} & \textbf{0.225} & 0.172 & 0.135 & 0.128 & -- & -- & 0.119 & -- \\
IoU & 0.120 & \textbf{0.157} & \textbf{0.133} & 0.100 & 0.073 & 0.069 & -- & -- & 0.069 & -- \\
\addlinespace
\multicolumn{11}{@{}l}{\textit{Node selection}} \\
TPR & 0.987 & 0.977 & \textbf{1.000} & \textbf{1.000} & \textbf{1.000} & \textbf{1.000} & \textbf{1.000} & \textbf{1.000} & 0.413 & -- \\
FPR & \textbf{0.0014} & \textbf{0.0215} & 0.0886 & 0.0989 & 0.6657 & 0.4248 & 0.1457 & 0.1837 & 0.3957 & -- \\
PPV & \textbf{0.998} & \textbf{0.897} & 0.862 & 0.575 & 0.441 & 0.279 & 0.787 & 0.468 & 0.325 & -- \\
$F_1$ & \textbf{0.991} & \textbf{0.918} & 0.917 & 0.716 & 0.593 & 0.411 & 0.870 & 0.611 & 0.334 & -- \\
\addlinespace
\multicolumn{11}{@{}l}{\textit{Functional association detection}} \\
FFADR & 0.030 & 0.190 & -- & -- & -- & -- & -- & -- & -- & -- \\
TFADR & 1.000 & 1.000 & -- & -- & -- & -- & -- & -- & -- & -- \\
\midrule
\multicolumn{11}{@{}l}{\textbf{Panel B: Case 2 (nonlinear functional regression)}} \\
\addlinespace[2pt]
\multicolumn{11}{@{}l}{\textit{Domain selection}} \\
TPR & 0.150 & 0.172 & \textbf{0.224} & \textbf{0.213} & 0.050 & 0.050 & -- & -- & 0.185 & -- \\
FPR & \textbf{0.0112} & \textbf{0.0030} & 0.0968 & 0.0458 & 0.0211 & 0.0075 & -- & -- & 0.1660 & -- \\
PPV & \textbf{0.473} & \textbf{0.547} & 0.145 & 0.097 & 0.165 & 0.151 & -- & -- & 0.057 & -- \\
$F_1$ & \textbf{0.217} & \textbf{0.249} & 0.165 & 0.129 & 0.072 & 0.070 & -- & -- & 0.081 & -- \\
IoU & \textbf{0.133} & \textbf{0.155} & 0.094 & 0.072 & 0.038 & 0.037 & -- & -- & 0.045 & -- \\
\addlinespace
\multicolumn{11}{@{}l}{\textit{Node selection}} \\
TPR & 0.977 & 0.963 & 0.927 & 0.953 & 0.903 & 0.903 & \textbf{1.000} & \textbf{1.000} & 0.397 & -- \\
FPR & \textbf{0.0229} & \textbf{0.0330} & 0.1057 & 0.0889 & 0.5257 & 0.2930 & 0.2071 & 0.3096 & 0.4129 & -- \\
PPV & \textbf{0.968} & \textbf{0.890} & 0.834 & 0.602 & 0.510 & 0.382 & 0.726 & 0.405 & 0.285 & -- \\
$F_1$ & \textbf{0.963} & \textbf{0.898} & 0.858 & 0.717 & 0.613 & 0.486 & 0.828 & 0.526 & 0.303 & -- \\
\addlinespace
\multicolumn{11}{@{}l}{\textit{Functional association detection}} \\
FFADR & 0.100 & 0.240 & -- & -- & -- & -- & -- & -- & -- & -- \\
TFADR & 1.000 & 0.990 & -- & -- & -- & -- & -- & -- & -- & -- \\
\bottomrule
\end{tabular}%
}
\par\smallskip
\begin{minipage}{\textwidth}
\footnotesize
\textit{Note:} Selection performance measures are averaged
over 100 alternative replicates. The false functional association detection rate (FFADR)
and true functional association detection rate (TFADR)
are calculated over 100 null and 100 alternative
replicates, respectively. PPV is averaged over
replicates with nonempty estimated informative sets.
For $P=30$, FLM-BS(13) is unavailable because the unrestricted
spline regression is not identifiable.
Bold values indicate the best selection performance for each metric and predictor dimensionality (ties retained). Dashes indicate unavailable or inapplicable results.
\end{minipage}
\end{table}

\paragraph{Functional predictor selection}
BFGIM achieves the highest functional predictor
selection PPV and $F_1$ score, as well as the
lowest FPR, across both simulation settings
and predictor dimensionalities. Under Case 1, BFGIM attains node-selection $F_1$ scores of 0.991 and 0.918 for $P=10$
and $P=30$, respectively. The corresponding
PPVs are 0.998 and 0.897, with TPRs of
0.987 and 0.977. Under Case 2, the corresponding $F_1$ scores
are 0.963 and 0.898, with PPVs of 0.968
and 0.890, respectively. Although several competing methods achieve
higher TPRs, these improvements in sensitivity
are accompanied by substantially higher
false-positive rates.

The advantages of BFGIM are particularly
pronounced at the higher predictor dimensionality.
For $P=30$, the highest competing node-selection $F_1$ scores are 0.716 and 0.717 under Cases 1 and 2, respectively, compared with
0.918 and 0.898 for BFGIM. Furthermore, the relatively modest reduction
in BFGIM's predictor selection performance
when transitioning from the linear to the
nonlinear setting suggests that the proposed
procedure remains effective in identifying
relevant functional predictors in the presence
of nonlinear and nonadditive associations,
despite relying on linear correlation summaries to construct its empirical external fields.

\paragraph{Functional subdomain selection}
BFGIM exhibits the lowest observation-level
FPR and highest PPV across all four simulation
configurations. Under Case 1, BFGIM achieves domain-selection
PPVs of 0.594 and 0.566 for $P=10$ and
$P=30$, respectively. The corresponding
values under Case 2 are 0.473 and 0.547. However, the corresponding TPRs range from
0.126 to 0.172, indicating that the procedure
typically identifies only a limited portion
of the true informative subdomains.

Fused Lasso consistently achieves higher
domain-selection TPRs, but selects substantially
more irrelevant observation points, resulting
in lower PPVs. For Case 1 with $P=10$, Fused Lasso achieves
the highest domain-selection $F_1$ score
and IoU. For the remaining three configurations,
BFGIM achieves the highest values for both
measures. In particular, under Case 2 with $P=30$,
BFGIM achieves a domain-selection $F_1$ score
of 0.249 and an IoU of 0.155, compared
with 0.129 and 0.072 for Fused Lasso,
respectively.

\paragraph{Selection under the null hypothesis}
Under the global null hypothesis, BFGIM
exhibits low false-positive selection rates
at both the functional predictor and
observation levels. The empirical node-selection FPRs are
0.005 and 0.043 for Case 1 with $P=10$
and $P=30$, respectively. The corresponding
values under Case 2 are 0.030 and 0.062.

BFGIM achieves the lowest node-selection
FPR among the competing methods in all
four null experiments. At the observation level, no false-positive
selections are observed in three of the four
configurations, while an FPR of 0.00006
is observed for Case 2 with $P=10$. In contrast, the FPCA-GP selection rule
exhibits substantially higher node-selection
false-positive rates under the global null,
ranging from approximately 0.984 to 1.000.

\paragraph{Global functional association assessment}

BFGIM achieves empirical TFADR of 1.000
in both configurations under Case 1 and
in Case 2 with $P=10$. For Case 2 with
$P=30$, the empirical power is 0.990.
The empirical FFADRs are
0.030 and 0.190 under Case 1 for $P=10$
and $P=30$, respectively, and 0.100 and
0.240 in the corresponding independent
null experiments under Case 2. These elevated false-positive decision
rates warrant further investigation of
the calibration of global association
decisions in high-dimensional functional
regression. 

\section{Functional Brain Networks in Autism Spectrum Disorder}
\label{L6}

We applied BFGIM to resting-state functional magnetic resonance imaging (fMRI)
data from the Autism Brain Imaging Data Exchange (ABIDE) \citep{DiMartino2014}
to identify brain regions and functional subdomains associated with Autism
Diagnostic Observation Schedule (ADOS) scores. Of 341 initially considered
individuals, 183 (173 with ASD and 10 controls) met the acquisition and data
availability criteria, with a repetition time of 2 seconds and 100 retained
observations per region. We jointly analyzed 100 regions across seven functional
networks defined by \citet{yeo_organization_2011} (Table~\ref{tbl_brain}),
including age at scan and sex as scalar covariates.

We constructed the Ising interaction matrix using known network memberships.
Let $G_g$ denote the set of regions in network $g$ and $P_g=|G_g|$.
We set $\omega_{pq}=\lambda/(P_g-1)$ if $p\neq q$ and $p,q\in G_g$, and
$\omega_{pq}=0$ otherwise, with $\lambda=2$. This normalization gives each
region the same total interaction weight, encouraging within-network agreement
without requiring joint selection (see Appendix H).

The empirical-Bayes external-field parameters were estimated jointly across
all regions using squared partial correlations with ADOS scores, adjusting
for age and sex, and held fixed across four MCMC chains of 48,000 iterations
(1,000 burn-in each), yielding 188,000 retained samples. The prior probability
of global association was 0.5, admissible subdomain lengths ranged from 1 to 20
observation points, and selection used a joint posterior inclusion threshold
of 0.5.

\paragraph{Results}

The joint analysis of all functional brain regions
yielded a global posterior functional association
probability of $0.96354$, indicating substantial posterior support,
under the specified model, for an association
between functional brain activity and ADOS scores
beyond the included demographic covariates. Of the 100 candidate functional brain regions,
64 exhibited joint posterior inclusion
probabilities exceeding 0.5. All regions belonging to the Default Mode,
Visual, and Limbic networks were selected.
The Salience/Ventral Attention network exhibited
a similarly distributed pattern, with 10 of its
12 regions selected. In contrast, the Control, Dorsal Attention,
and SomatoMotor networks exhibited more localized
patterns of regional selection, with a relatively small
subset of their constituent regions identified
as potentially informative. Table~\ref{tbl_brain} summarizes these
regional selection results.

\begin{table}[!htbp]
\centering
\caption{Network-level posterior inclusion probabilities
and regional selection results in the joint ABIDE
analysis. Networks are ordered by posterior inclusion
probability, with ties resolved by the proportion
of selected regions and network size.}
\label{tbl_brain}
\footnotesize
\setlength{\tabcolsep}{3pt}
\renewcommand{\arraystretch}{1.0}
\resizebox{\textwidth}{!}{%
\begin{tabular}{@{}lccclc@{}}
\toprule
Network & Total & Selected & Selected & Selected region(s) & Region PIP \\
 & regions & regions & proportion & & \\
\midrule
Default Mode & 24 & 24 & 100.0\% & All 24 regions & 0.8944--0.9635 \\
\addlinespace[2pt]
Visual & 17 & 17 & 100.0\% & All 17 regions & 0.7775--0.9635 \\
\addlinespace[2pt]
Limbic & 5 & 5 & 100.0\% & All 5 regions & 0.8705--0.9635 \\
\addlinespace[2pt]
Salience/Ventral Attention & 12 & 10 & 83.3\% & LH-FrOperIns-2 & 0.9635 \\
 & & &  & LH-PFCl-1 & 0.9635 \\
 & & &  & RH-FrOperIns-1 & 0.9635 \\
 & & &  & RH-Med-2 & 0.9635 \\
 & & &  & RH-TempOccPar-1 & 0.9570 \\
 & & &  & RH-TempOccPar-2 & 0.9429 \\
 & & &  & RH-Med-1 & 0.8444 \\
 & & &  & LH-Med-3 & 0.6258 \\
 & & &  & LH-Med-1 & 0.6183 \\
 & & &  & LH-ParOper-1 & 0.5675 \\
\addlinespace[2pt]
Control & 13 & 3 & 23.1\% & LH-PFCl-1 & 0.9635 \\
 & & &  & LH-Cing-1 & 0.9635 \\
 & & &  & RH-Cing-1 & 0.9635 \\
\addlinespace[2pt]
Dorsal Attention & 15 & 3 & 20.0\% & LH-PrCv-1 & 0.9635 \\
 & & &  & LH-Post-1 & 0.9635 \\
 & & &  & RH-Post-1 & 0.9635 \\
\addlinespace[2pt]
SomatoMotor & 14 & 2 & 14.3\% & RH-1 & 0.9635 \\
 & & &  & LH-1 & 0.8808 \\
\midrule
Total & 100 & 64 & 64.0\% & & \\
\midrule
\multicolumn{6}{@{}l}{Network PIP (all seven networks): 0.9635} \\
\bottomrule
\end{tabular}%
}
\par\vspace{3pt}
\begin{minipage}{\linewidth}
\footnotesize
\textit{Note:} PIP denotes posterior inclusion probability. Network PIP is
 the joint posterior probability of global functional association and inclusion
of at least one region in the network. Region PIP is the joint posterior
probability of global functional association and inclusion of the corresponding
region. Regions are selected when their joint PIPs exceed 0.5. For fully
selected networks, regional PIP ranges are reported; otherwise, individual
selected regions and their PIPs are listed. LH and RH denote left and right
hemispheres, respectively. PIPs are rounded to four decimal places.
\end{minipage}
\end{table}

Of the 100 regions, 64 had joint posterior inclusion probabilities exceeding
0.5. All Default Mode, Visual, and Limbic regions were selected, with
probabilities ranging from 0.8944 to 0.9635, 0.7775 to 0.9635, and
0.8705 to 0.9635, respectively. These distributed patterns suggest
associations with ADOS scores across regions involved in large-scale functional
interactions \citep{Menon2010,Chen2022}, visual processing and social attention
\citep{Fox2005,yeo_organization_2011,Pelphrey2002,Dalton2005}, and emotional
and motivational processing \citep{Lee2016,Haznedar2000,Green2016}.
The Salience/Ventral Attention network also showed distributed selection
(10 of 12 regions; probabilities 0.5675--0.9635), whereas the Control,
Dorsal Attention, and SomatoMotor networks showed more localized selection
(3 of 13, 3 of 15, and 2 of 14 regions, respectively). These patterns illustrate
that the Ising prior does not impose all-or-none network selection.
Detailed regional results are reported in Table~\ref{tbl_brain}.

Although the posterior regional inclusion
probabilities identify both distributed and
localized patterns of functional region selection,
none of the individual functional observation
points exceeded the joint posterior inclusion
threshold of 0.5.

This finding is not unexpected in the context
of resting-state fMRI, where functional trajectories
are not synchronized to common externally defined
stimuli or experimental events across subjects. Consequently, associations between regional
functional activity and ADOS scores need not
be attributable to consistently localized
temporal subdomains across individuals. The maximum pointwise posterior inclusion probability
conditional on both global functional association and
regional inclusion was 0.16200 across the selected
regions, while the maximum joint posterior inclusion
probability was 0.15607. The distinction between regional inclusion
and functional subdomain inclusion is
particularly relevant for resting-state fMRI.
The identification of potentially informative
brain regions does not necessarily imply that
their associations with the response can be
localized to a common temporal interval
across subjects. The proposed methodology retains this uncertainty
rather than imposing particular informative
intervals where the available data provide
insufficient evidence for their localization.

\section{Discussion}\label{sec:discussion}

BFGIM provides a unified framework for functional subdomain selection, network-informed functional predictor selection, and global functional association assessment in the presence of nonlinear and nonadditive functional effects and scalar covariates. A key feature is the Ising graphical prior with empirical external-field parameters estimated through an auxiliary variational Bayes procedure. Our simulations demonstrate favorable predictor selection performance under both functional linear and nonlinear models.

In the ABIDE application, BFGIM identified 64 of 100 functional brain regions as potentially informative for ADOS scores after accounting for age and sex. Despite substantial posterior support for regional inclusion, no functional observation points exceeded the joint posterior inclusion threshold of 0.5. Conditional pointwise inclusion probabilities showed limited departure from their prior counterparts, consistent with the unsynchronized nature of resting-state fMRI. These findings illustrate the importance of distinguishing global, network-level, regional, and subdomain associations and provide candidates for further investigation.

Future research includes jointly estimating network
interactions and selecting functional predictors,
extending the theoretical results to more general
Ising priors and covariance hyperpriors, improving
functional subdomain recovery, and developing calibrated
global association decision rules that account for
response-informed prior specification. Developing more
efficient posterior sampling algorithms would also
facilitate larger-scale applications.

\section*{SUPPLEMENTARY MATERIAL}
The proposed algorithms are implemented
in \texttt{R}, with code available at
\url{https://github.com/msalem7777/Bayesian-Multitask-Learning}.

\bibliographystyle{plainnat} 
\bibliography{biomsample}

\label{lastpage}
\newpage

\begin{figure}[!htbp]
\centering
\includegraphics[width=0.95\textwidth]{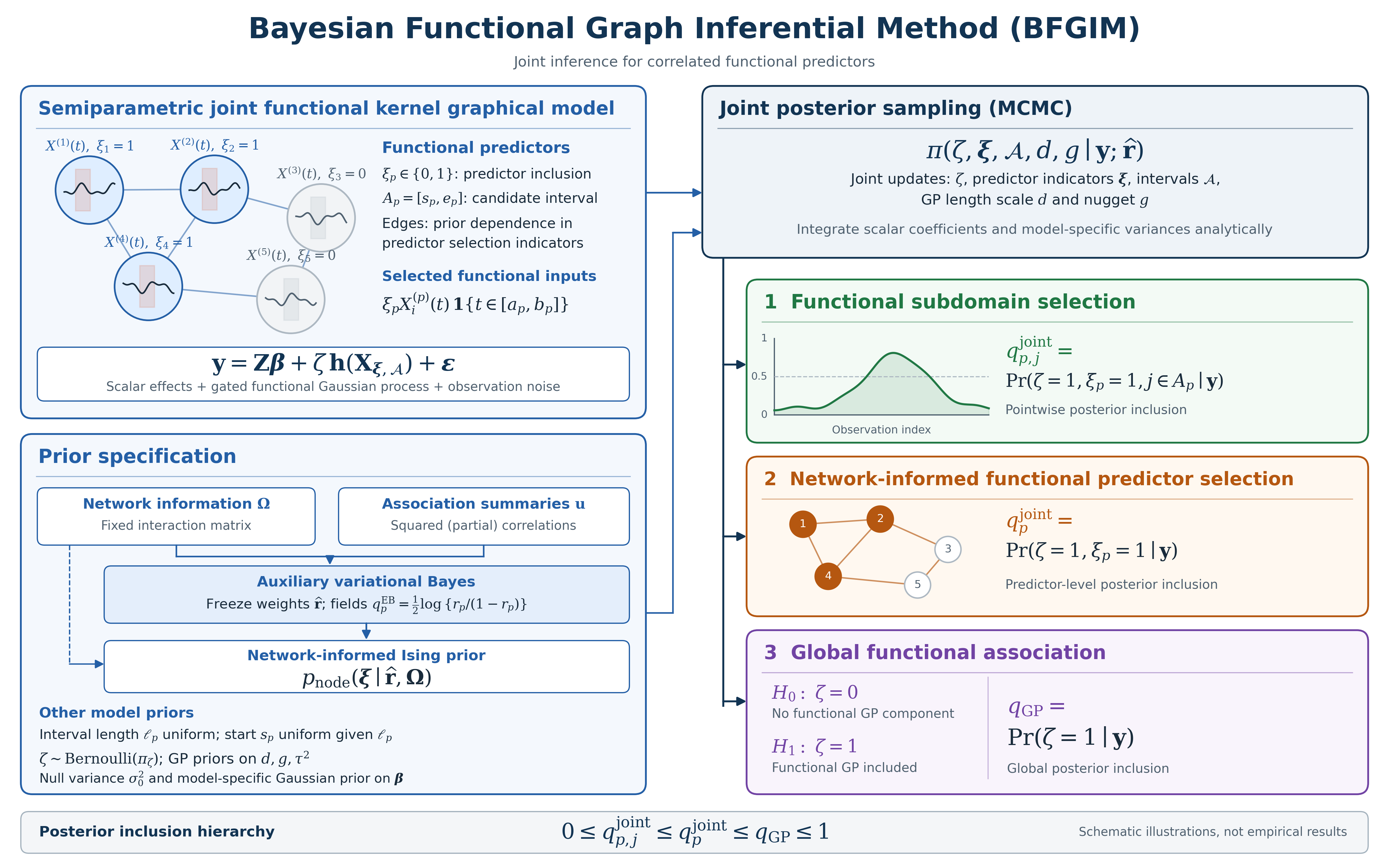}
\caption{Overview of the Bayesian Functional Graph Inferential
Method (BFGIM) for functional subdomain selection, network-informed
functional predictor selection, and global functional association
assessment. The functional-input Gaussian process regression model
incorporates scalar covariates, predictor-specific inclusion indicators,
unknown contiguous subdomains, and a global functional association
indicator. An auxiliary variational Bayes approximation estimates the
empirical external fields of the Ising prior before joint posterior
sampling. All three inferential tasks are addressed using posterior
inclusion probabilities from the same Markov chains. The illustrated
functional trajectories and inclusion patterns are schematic.}
\label{BMIM_fig1}
\end{figure}
\begin{figure}[!htbp]
    \centering
    \includegraphics[width=0.95\textwidth]{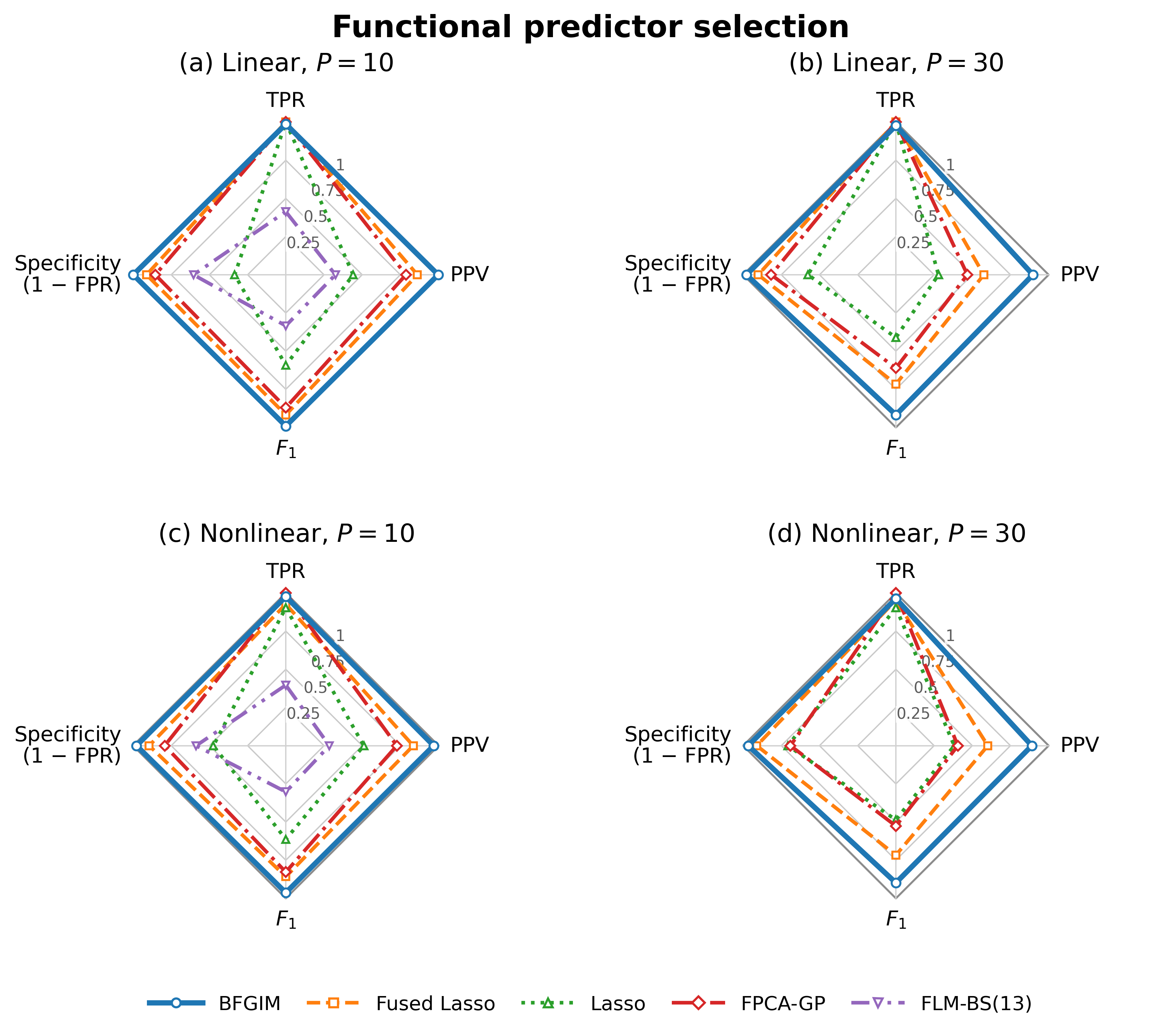}
    \caption{Functional predictor selection performance across the linear
    and nonlinear simulation settings with $N=200$ and $P\in\{10,30\}$.
    Results are averaged over 100 alternative replicates per configuration,
    with PPV averaged over replicates with nonempty estimated informative
    sets. The axes represent the true positive rate (TPR), positive
    predictive value (PPV), $F_1$ score, and specificity ($1-\mathrm{FPR}$),
    where FPR denotes the false positive rate. All axes range from zero to
    one, with larger values indicating better performance. Results for
    FLM-BS(13) are unavailable for $P=30$ and are omitted.}
    \label{fig:bfgim_radar_nodes}
\end{figure}

\begin{figure}[!htbp]
    \centering
    \includegraphics[width=0.95\textwidth]{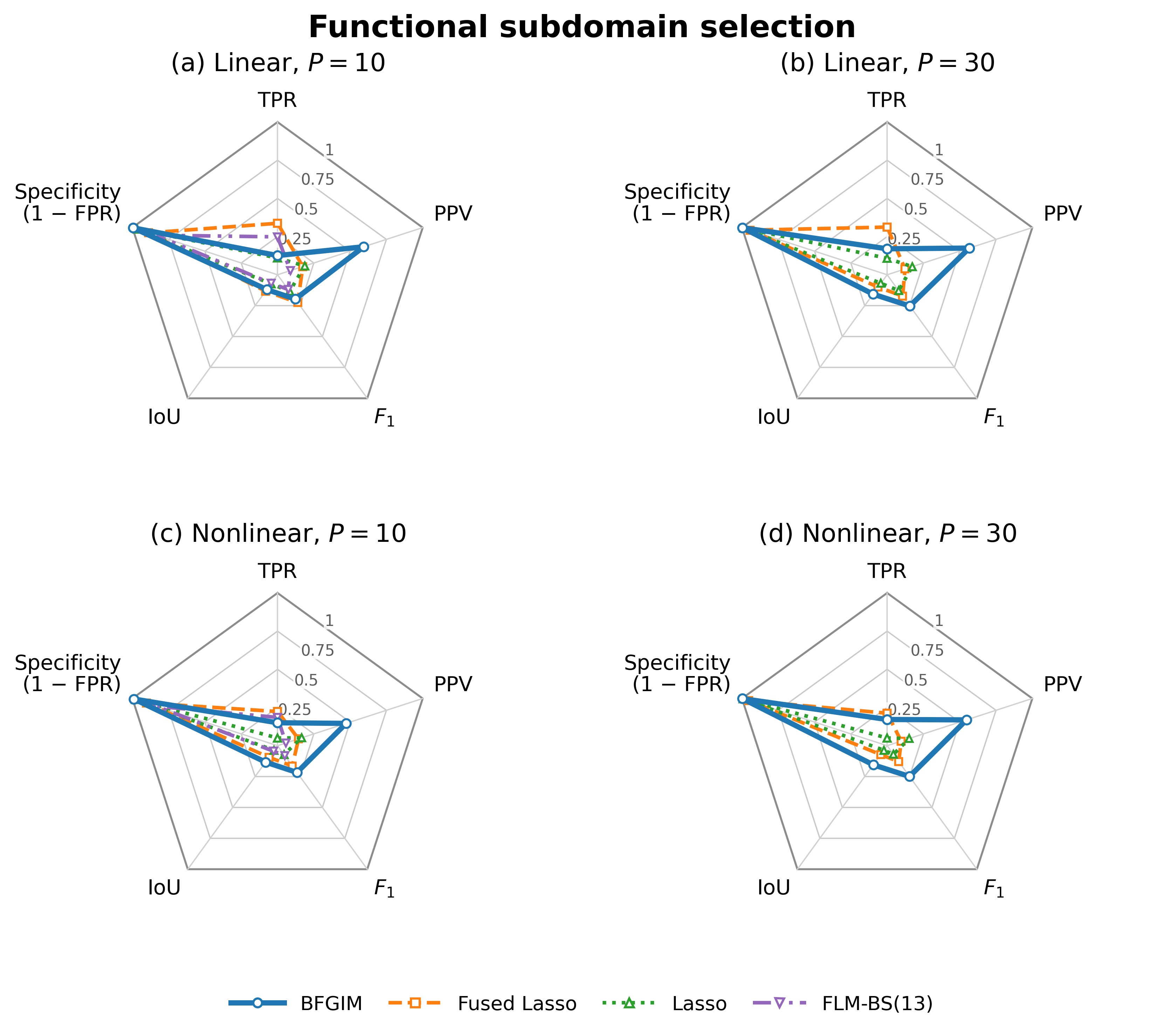}
    \caption{Functional subdomain selection performance across the linear
    and nonlinear simulation settings with $N=200$ and $P\in\{10,30\}$.
    Results are averaged over 100 alternative replicates per configuration,
    with PPV averaged over replicates with nonempty estimated informative
    sets. The axes represent the true positive rate (TPR), positive
    predictive value (PPV), $F_1$ score, intersection-over-union (IoU),
    and specificity ($1-\mathrm{FPR}$). All axes range from zero to one,
    with larger values indicating better performance. FPCA-GP does not
    directly select functional observation points, and FLM-BS(13) is
    unavailable for $P=30$; the corresponding curves are omitted.}
    \label{fig:bfgim_radar_domains}
\end{figure}
\begin{figure}[!htbp]
    \centering
    \includegraphics[width=0.95\linewidth]{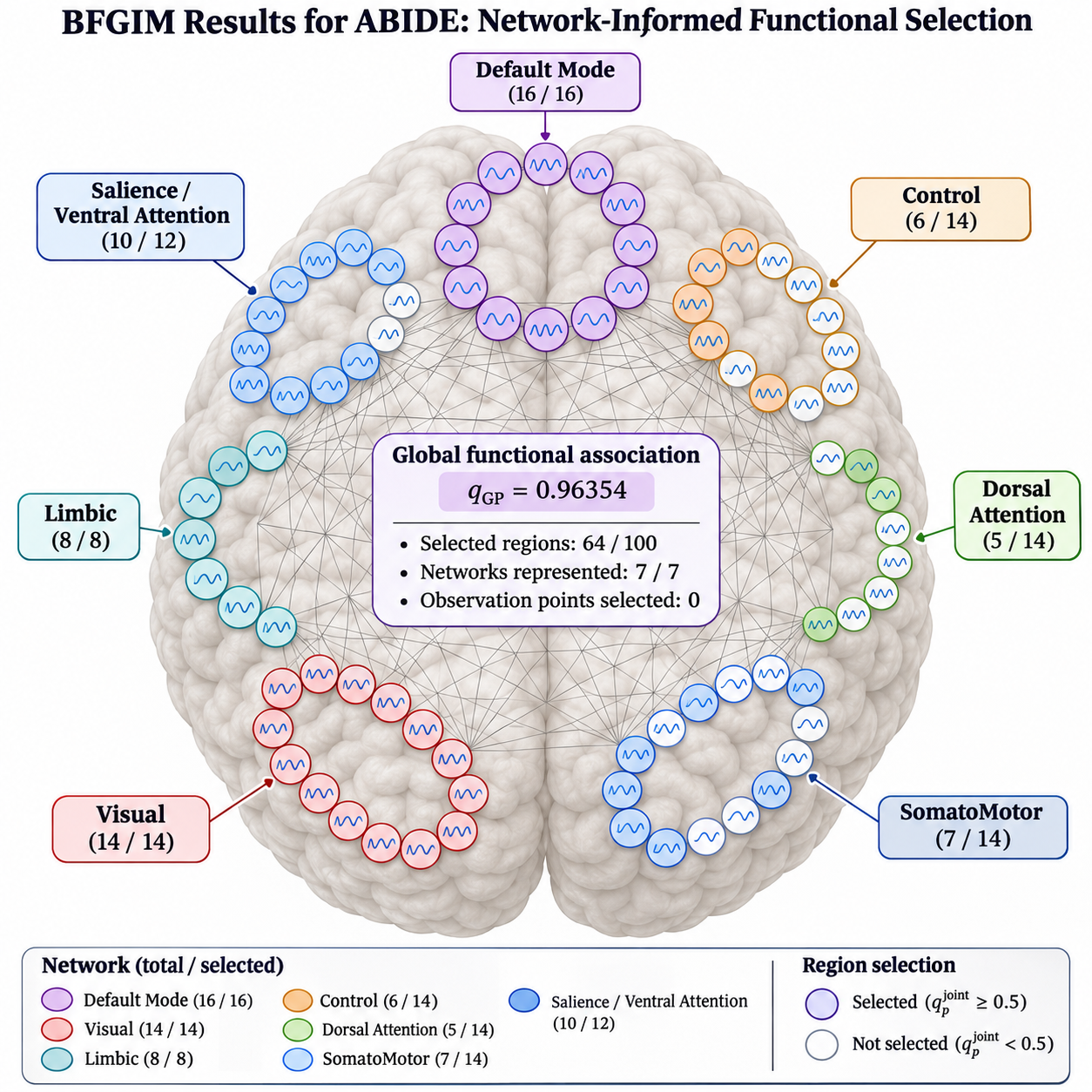}
    \caption{Illustration of network-informed functional
    region selection in the joint ABIDE analysis.
    Each node represents a functional brain region,
    with blue nodes indicating regions whose joint
    posterior inclusion probabilities exceed 0.5.
    Edges represent the prespecified within-network
    interactions in the Ising prior. The numbers
    accompanying each network indicate the selected
    and total numbers of constituent regions.
    Node positions and functional trajectories are
    schematic and do not represent anatomical
    parcel locations or observed fMRI trajectories.}
    \label{DM_illust}
\end{figure}

\clearpage
\begin{center}
{\Large Supplementary Materials for Joint Bayesian Network-Informed Functional Inference}
\end{center}
\section*{Appendix A: Additional Details of Prior Specification}
\setcounter{equation}{0}
\renewcommand{\theequation}{A.\arabic{equation}}
\renewcommand{\theHequation}{A.\arabic{equation}}
\setcounter{subsection}{0}
\renewcommand{\thesubsection}{A.\arabic{subsection}}
\renewcommand{\theHsubsection}{A.\arabic{subsection}}
\subsection{Functional Subdomain Prior}

For each functional predictor $p$, let
$A_p=[s_p,e_p]$ denote its candidate contiguous
functional interval, with length
$\ell_p=e_p-s_p+1$. We restrict the candidate intervals to satisfy
 $\ell_{\min} \leq \ell_p \leq \min(T_p,L_{\max}), \qquad 1\leq s_p\leq T_p-\ell_p+1,$ 
where $\ell_{\min}$ and $L_{\max}$ are prespecified
minimum and maximum interval lengths, respectively,
measured in numbers of observations. Let
$\mathcal L_p = \{\ell_{\min},\ldots,\min(T_p,L_{\max})\}$
denote the set of admissible interval lengths. We assign a discrete uniform prior to the interval
length and, conditional on the length, a discrete
uniform prior to the starting index:
\begin{equation}\label{eq:bmim_domain_prior}
\Pr(\ell_p=\ell)
=
\frac{1}{|\mathcal L_p|},
\qquad \ell\in\mathcal L_p,\qquad \Pr(s_p=s\mid\ell_p=\ell)
=
\frac{1}{T_p-\ell+1},
\end{equation}
for $s=1,\ldots,T_p-\ell+1$.

Since $e_p=s_p+\ell_p-1$, the prior probability
of an admissible interval is
\begin{equation*}
p(A_p)
=
\frac{1}{
|\mathcal L_p|(T_p-\ell_p+1)
}.
\end{equation*}
Inadmissible intervals are assigned zero prior
probability.

The interval prior assigns equal total probability
to each admissible length and equal probability to
all possible starting positions conditional on
that length.

Assuming prior independence among the functional
intervals, their joint prior is
\begin{equation}\label{eq:bmim_joint_interval_prior}
p(\mathcal A)
=
\prod_{p=1}^{P}p(A_p).
\end{equation}

Although the functional intervals are independent
a priori, their posterior distributions are
generally dependent through the joint functional
regression likelihood. Intervals associated with excluded functional
predictors do not contribute to the functional-input
kernel and are retained as auxiliary parameters
during posterior computation.

\subsection{Functional-input Gaussian Process Parameter Priors}

We assign independent prior distributions to the
kernel length scale $d$, the nugget $g$, and the
$f$-GP signal variance $\tau^2$. To accommodate differences in the scale of the
functional distances across datasets, we define
an input-dependent distance normalization using
the complete standardized functional trajectories.

Let
$\mathbf D_{\mathrm{full}} = \sum_{p=1}^{P} \mathbf D_p([1,T_p])$,
where $\mathbf D_p([1,T_p])$ denotes the
distance matrix constructed using the complete
recorded trajectory of functional predictor $p$. Define the distance scale
\begin{equation*}
s_D
=
\operatorname{median}
\left\{
[\mathbf D_{\mathrm{full}}]_{ii'}:
i<i',\
[\mathbf D_{\mathrm{full}}]_{ii'}>0
\right\}.
\end{equation*}
If no positive distances exist, we set $s_D=1$. The distance scale is computed once before
posterior inference and is held fixed throughout
sampling, independently of changes in the
functional predictor and subdomain configurations. Following the mixture-prior approach of
Gramacy and Lee (2008; see the references in the main manuscript), we specify
\begin{equation*}
\frac{d}{s_D}
\sim
\frac{1}{2}G(1,20)
+
\frac{1}{2}G(10,10),\qquad g\sim G(1,1),
\end{equation*}
where $G(a,r)$ denotes the gamma distribution
with shape parameter $a$ and rate parameter $r$. The mixture prior accommodates different
length-scale regimes relative to the scale
of the complete functional distances.

For the $f$-GP signal variance and the observation-error
variance under the null model, we assign
 $\tau^2\sim IG(a_\tau,r_\tau),\qquad \sigma_0^2\sim IG(a_0,r_0),$ 
where $IG(a,r)$ denotes the inverse-gamma
distribution with density
$p(v) = \frac{r^a}{\Gamma(a)} v^{-(a+1)} \exp\left(-\frac{r}{v}\right)$, $v>0$.

The use of inverse-gamma priors permits
analytical integration of the model-specific
variance parameters during posterior computation. The default hyperparameter values are
$a_\tau=a_0=2$ and $r_\tau=r_0=1$.
These variance-prior hyperparameters may be
adjusted to reflect the measurement units
of the response.

For the conjugate Gaussian coefficient prior
in (7) in the main manuscript, the computational
defaults are
$\boldsymbol\beta_0=\mathbf 0, \; \mathbf B_0=100\mathbf I_S.$

\subsection{Joint Prior Specification}

Let
$\boldsymbol\theta = (\boldsymbol\xi,\mathcal A,d,g,\tau^2,\sigma_0^2)$
collect the functional selection and covariance
parameters, together with the model-specific
variance parameters. Conditional on the functional inputs, scalar design,
specified interaction matrix, and fixed empirical
external fields, we assume prior independence among
the global indicator, node-selection configuration,
functional intervals, and covariance parameters,
except for the model-specific dependence of
$\boldsymbol\beta$ on the observation-error variance. The complete joint prior specification is
\begin{equation*}
\begin{aligned}
&p(\zeta,\boldsymbol\theta,\boldsymbol\beta
\mid\widehat{\mathbf r},\boldsymbol\Omega)\; =
p(\zeta)\,
p_{\mathrm{node}}(\boldsymbol\xi
\mid\widehat{\mathbf r},\boldsymbol\Omega)
\prod_{p=1}^{P}p(A_p)\; \times
p(d)\,p(g)\,p(\tau^2)\,p(\sigma_0^2)\\
&\qquad\times
p(\boldsymbol\beta
\mid\zeta,\tau^2,g,\sigma_0^2),
\end{aligned}
\end{equation*}
where
$p(\zeta) = \pi_\zeta^\zeta (1-\pi_\zeta)^{1-\zeta},$
and the conditional coefficient prior is given
by (7) in the main manuscript.

When $\zeta=0$, the functional parameters
$(\boldsymbol\xi,\mathcal A,d,g,\tau^2)$
do not enter the response likelihood or the
conditional coefficient prior. They are retained
as auxiliary parameters, with their distributions
given by the corresponding normalized priors. Similarly, when $\zeta=1$, the null-model variance
$\sigma_0^2$ is retained as an auxiliary parameter
with its independent prior distribution. The node-selection distribution is restricted to
nonempty configurations under both global indicator
states. Under $\zeta=0$, however, these configurations
are auxiliary states and do not represent active
functional associations. Using the same auxiliary functional parameter priors
under both global indicator states facilitates
transitions between the null and alternative models
without introducing different parameter dimensions
into the Markov chain. When scalar covariates are absent, the coefficient
vector and its conditional prior are omitted.
When global association assessment is not required,
we fix $\zeta=1$.

\clearpage
\section*{Appendix B: Likelihood with Marginalized Scalar Regression Coefficients}
\setcounter{equation}{0}
\renewcommand{\theequation}{B.\arabic{equation}}
\renewcommand{\theHequation}{B.\arabic{equation}}
\setcounter{subsection}{0}
\renewcommand{\thesubsection}{B.\arabic{subsection}}
\renewcommand{\theHsubsection}{B.\arabic{subsection}}
The conjugate Gaussian prior in
(7) in the main manuscript allows us to integrate
the scalar regression coefficients analytically. Define
$\mathbf B_Z=\mathbf Z\mathbf B_0\mathbf Z^T.$

Under the null model, integrating over
$\boldsymbol\beta$ gives
\begin{equation}\label{eq:bmim_null_integrated_beta}
\underline{\mathbf y}
\mid\zeta=0,\sigma_0^2
\sim
N_N\left(
\mathbf Z\boldsymbol\beta_0,
\sigma_0^2(\mathbf I_N+\mathbf B_Z)
\right).
\end{equation}

Under the alternative model, integrating over
$\boldsymbol\beta$ gives
\begin{equation}\label{eq:bmim_alt_integrated_beta}
\underline{\mathbf y}
\mid\zeta=1,\boldsymbol\xi,\mathcal A,d,g,\tau^2
\sim
N_N\left(
\mathbf Z\boldsymbol\beta_0,
\tau^2\left[
\mathbf K_{\boldsymbol\xi,\mathcal A}(d)
+g(\mathbf I_N+\mathbf B_Z)
\right]
\right).
\end{equation}

The covariance multipliers and centered-response models
are given in (12) in the main manuscript
and (13) in the main manuscript, respectively.

The matrix $\mathbf B_Z$ depends only on the scalar
design matrix and the fixed prior covariance
multiplier. It can therefore be computed once before
posterior sampling.

The analytically integrated formulation constitutes
our default approach to posterior computation.
Alternatively, the scalar regression coefficients
may be retained as explicit parameters and sampled
from their Gaussian full conditional distribution.
Both approaches are based on the same statistical
model and prior specification, and yield the same
marginal posterior distribution for the remaining
model parameters when the Markov chains have converged. Even when the scalar regression coefficients are
integrated out during model updates, their posterior
distributions can be recovered through conditional
Gaussian sampling. When scalar covariates are absent, the regression
component is omitted and $\mathbf B_Z=\mathbf 0$,
so that the formulation reduces to $f$-GPR. 

\clearpage
\section*{Appendix C: Detailed Posterior Sampling Procedures}
\setcounter{equation}{0}
\renewcommand{\theequation}{C.\arabic{equation}}
\renewcommand{\theHequation}{C.\arabic{equation}}
\setcounter{subsection}{0}
\renewcommand{\thesubsection}{C.\arabic{subsection}}
\renewcommand{\theHsubsection}{C.\arabic{subsection}}
\subsection{Markov Chain Monte Carlo Estimation}

We construct a Markov chain Monte Carlo (MCMC)
procedure based on the marginal joint posterior
distribution in (17) in the main manuscript.
Each iteration updates the covariance parameters,
functional subdomains, functional predictor
selection indicators, and global association
indicator. The integrated variance parameters
and, if desired, the scalar regression coefficients
are subsequently sampled from their conditional
posterior distributions.

\paragraph{Covariance parameters}
Conditional on $\zeta=1$, we update the length
scale $d$ using a Metropolis--Hastings (MH)
procedure that combines two proposal mechanisms.

With probability $\rho_d$, an independent
candidate $d^*$ is drawn from its prior
distribution in Section 3 of the main manuscript.
Since the prior and proposal densities coincide,
the acceptance probability is
\begin{equation}\label{eq:bmim_d_prior_mh}
\alpha_d^{\mathrm{prior}}
=
\min\left\{
1,
\frac{
m_1(\underline{\mathbf y}\mid
\boldsymbol\xi,\mathcal A,d^*,g)
}{
m_1(\underline{\mathbf y}\mid
\boldsymbol\xi,\mathcal A,d,g)
}
\right\}.
\end{equation}

With probability $1-\rho_d$, a local proposal
is generated on the logarithmic scale:
$\log d^*=\log d+\eta_d, \; \eta_d\sim N(0,s_d^2).$
The corresponding acceptance probability is
\begin{equation}\label{eq:bmim_d_local_mh}
\alpha_d^{\mathrm{local}}
=
\min\Bigg\{
1,\,
\frac{
m_1(\underline{\mathbf y}\mid
\boldsymbol\xi,\mathcal A,d^*,g)
}{
m_1(\underline{\mathbf y}\mid
\boldsymbol\xi,\mathcal A,d,g)
}\; \times
\frac{p(d^*)}{p(d)}
\frac{d^*}{d}
\Bigg\}.
\end{equation}

The two proposal mechanisms individually preserve
the conditional posterior distribution of $d$.
Their mixture permits both local exploration
and transitions between different length-scale
regimes. Conditional on the updated length scale, the
nugget is sampled using univariate slice sampling
on the transformed parameter $z_g=\log g$.
The conditional log posterior density of $z_g$,
up to an additive constant, is
\begin{equation}\label{eq:bmim_g_conditional}
\ell_m(\boldsymbol\xi,\mathcal A,d,e^{z_g})\; +
\log p(e^{z_g})+z_g.
\end{equation}
The last term is the logarithm of the Jacobian
associated with the transformation. When $\zeta=0$, the parameters $d$ and $g$
are independently sampled from their respective
prior distributions, since they do not enter
the null response likelihood.

\paragraph{Functional subdomains}
At each MCMC iteration, a prespecified number of
interval updates is performed. For each update,
a functional predictor $p$ is selected uniformly
at random. If $\zeta=0$ or $\xi_p=0$, the corresponding
interval does not enter the response likelihood
and is sampled directly from its prior
distribution $p(A_p)$. Otherwise, we propose a new interval $A_p^*$
using one of two mechanisms: an independent
draw from $p(A_p)$, or a local modification of
the current interval. The local proposal modifies one boundary by one
observation point or translates the entire interval
by one observation point. Let $\mathcal N_p(A_p)$
denote the set of admissible neighboring intervals,
subject to the interval constraints in Section 3 of the main manuscript.
A candidate interval is drawn uniformly from
$\mathcal N_p(A_p)$.

For an active functional predictor, the proposed
interval changes the total selected distance matrix
according to
\begin{equation}\label{eq:bmim_domain_distance_update}
\mathbf D_{\boldsymbol\xi,\mathcal A^*}
={}
\mathbf D_{\boldsymbol\xi,\mathcal A}
-\mathbf D_p(A_p)\; +\mathbf D_p(A_p^*).
\end{equation}

The MH acceptance probability for the proposed
interval is
\begin{equation}\label{eq:bmim_domain_mh}
\alpha_{A_p}
=
\min\Bigg\{
1,\,
\frac{
m_1(\underline{\mathbf y}\mid
\boldsymbol\xi,\mathcal A^*,d,g)
}{
m_1(\underline{\mathbf y}\mid
\boldsymbol\xi,\mathcal A,d,g)
}\; \times
\frac{p(A_p^*)}{p(A_p)}
\frac{q_A(A_p\mid A_p^*)}
{q_A(A_p^*\mid A_p)}
\Bigg\},
\end{equation}
where $q_A$ denotes the proposal probability
associated with the selected mechanism.

For an independent-prior proposal, the prior
and proposal ratios cancel. For a local proposal,
the reverse-to-forward proposal ratio is
\begin{equation}\label{eq:bmim_local_domain_ratio}
\frac{q_A(A_p\mid A_p^*)}
{q_A(A_p^*\mid A_p)}
=
\frac{|\mathcal N_p(A_p)|}
{|\mathcal N_p(A_p^*)|}.
\end{equation}

If the current interval has no admissible local
neighbors, the local update leaves it unchanged. This procedure accounts for differences in prior
interval probabilities and in the number of
admissible neighboring intervals.

\paragraph{Joint functional predictor and subdomain updates}
The relevance of a functional predictor may depend
on its associated subdomain. We therefore update
the node-selection indicator and its corresponding
interval jointly.

At each MCMC iteration, the functional predictors
are visited once in random order. For predictor
$p$, we propose
$\xi_p^*=1-\xi_p, \; A_p^*\sim p(A_p),$
while holding all other node indicators and
intervals fixed. Proposals resulting in an empty node configuration
are rejected. For an admissible proposal, define
$\boldsymbol\xi^* = (\xi_1,\ldots,\xi_{p-1},\xi_p^*, \xi_{p+1},\ldots,\xi_P)^T$, $\mathcal A^* = (A_1,\ldots,A_{p-1},A_p^*, A_{p+1},\ldots,A_P)$.

The proposed configuration changes the selected
distance matrix according to
\begin{equation}\label{eq:bmim_joint_distance_update}
\mathbf D_{\boldsymbol\xi^*,\mathcal A^*}
={}
\mathbf D_{\boldsymbol\xi,\mathcal A}
-\xi_p\mathbf D_p(A_p)\; +
\xi_p^*\mathbf D_p(A_p^*).
\end{equation}

Since the new interval is proposed independently
from its prior in both directions, the interval
prior and proposal probabilities cancel from
the MH acceptance ratio. Consequently, the acceptance probability for
the joint proposal is
\begin{equation}\label{eq:bmim_node_domain_mh}
\alpha_{\xi_p,A_p}
=
\min\Bigg\{
1,\,
\left[
\frac{
m_1(\underline{\mathbf y}\mid
\boldsymbol\xi^*,\mathcal A^*,d,g)
}{
m_1(\underline{\mathbf y}\mid
\boldsymbol\xi,\mathcal A,d,g)
}
\right]^\zeta\; \times
\frac{
p_{\mathrm{node}}
(\boldsymbol\xi^*\mid
\widehat{\mathbf r},\boldsymbol\Omega)
}{
p_{\mathrm{node}}
(\boldsymbol\xi\mid
\widehat{\mathbf r},\boldsymbol\Omega)
}
\Bigg\}.
\end{equation}

For an admissible node flip, the log ratio of
the node-selection prior probabilities in
(8) in the main manuscript simplifies to
\begin{equation}\label{eq:bmim_node_log_prior_ratio}
\log
\frac{
p_{\mathrm{node}}
(\boldsymbol\xi^*\mid
\widehat{\mathbf r},\boldsymbol\Omega)
}{
p_{\mathrm{node}}
(\boldsymbol\xi\mid
\widehat{\mathbf r},\boldsymbol\Omega)
}\; =
-2\widetilde\xi_p
\left(
q_p^{\mathrm{EB}}
+
\sum_{j\ne p}
\omega_{pj}\widetilde\xi_j
\right).
\end{equation}

Thus, the acceptance probability combines evidence
from $f$-GP likelihood
with the network-dependent and predictor-specific
preferences specified by the Ising prior. When $\zeta=0$, the likelihood ratio in
\eqref{eq:bmim_node_domain_mh} equals one, and
the joint node--interval update preserves the
corresponding auxiliary prior distribution. The empirically estimated external-field parameters
enter the prior probability ratio and do not
determine the proposal mechanism.

\paragraph{Global functional association indicator}
After updating the covariance parameters,
functional intervals, and node-selection
indicators, we sample the global indicator
from its marginal conditional posterior
distribution. From (17) in the main manuscript,
the conditional posterior odds of the
$f$-GP model are
\[
\frac{
\Pr(\zeta=1\mid
\boldsymbol\vartheta,\underline{\mathbf y};
\widehat{\mathbf r})
}{
\Pr(\zeta=0\mid
\boldsymbol\vartheta,\underline{\mathbf y};
\widehat{\mathbf r})
}
=
\frac{\pi_\zeta}{1-\pi_\zeta}
\frac{
m_1(\underline{\mathbf y}\mid
\boldsymbol\vartheta)
}{
m_0(\underline{\mathbf y})
}.
\]

The functional parameter priors cancel because
they are identical under the two global
indicator states.

Consequently, define
\begin{equation}\label{supp:global_logodds}
\Delta_\zeta(\boldsymbol\vartheta)
={}
\log\left(\frac{\pi_\zeta}{1-\pi_\zeta}\right)\; +
\log m_1(\underline{\mathbf y}\mid
\boldsymbol\vartheta)
-\log m_0(\underline{\mathbf y}).
\end{equation}

The global indicator is sampled according to
\begin{equation}\label{eq:bmim_zeta_update}
\zeta
\mid\boldsymbol\vartheta,
\underline{\mathbf y};
\widehat{\mathbf r}
\sim
\operatorname{Bernoulli}
\left[
\frac{1}{
1+\exp\{-\Delta_\zeta(\boldsymbol\vartheta)\}
}
\right].
\end{equation}

\subsection{Conditional Distribution of Regression Coefficients and Variances}

After the functional parameters and global
indicator have been updated, the model-specific
variance parameters are sampled from their
conditional posterior distributions. Under $f$-GP model,
Gaussian--inverse-gamma conjugacy gives
\begin{equation}\label{eq:joint_mod14}
\tau^2\mid\zeta=1,\boldsymbol\vartheta,
\underline{\mathbf y}\; \sim
IG\left(
a_\tau+\frac N2,\,
r_\tau+\frac{Q_1(\boldsymbol\vartheta)}{2}
\right).
\end{equation}
Under the scalar-only null model,
\begin{equation}\label{eq:bmim_null_variance_conditional}
\sigma_0^2\mid\zeta=0,\underline{\mathbf y}
\sim
IG\left(
a_0+\frac N2,\,
r_0+\frac{Q_0}{2}
\right).
\end{equation}The inactive variance parameter is sampled from
its independent prior distribution. Although the scalar regression coefficients
are integrated out during the preceding
posterior updates, their posterior distributions
can be recovered through conditional
Gaussian sampling. Under $\zeta=1$, let
$\mathbf C=\mathbf C_{\boldsymbol\xi,\mathcal A}(d,g)$
and define
\begin{equation}\label{eq:bmim_beta_conditional_parameters}
\mathbf V_1
=
\left(
\mathbf Z^T\mathbf C^{-1}\mathbf Z
+
\frac{\mathbf B_0^{-1}}{g}
\right)^{-1},\qquad \boldsymbol\mu_1
=
\mathbf V_1
\left(
\mathbf Z^T\mathbf C^{-1}\underline{\mathbf y}
+
\frac{\mathbf B_0^{-1}\boldsymbol\beta_0}{g}
\right).
\end{equation} The conditional posterior distribution of the
scalar regression coefficients is
\begin{equation}\label{eq:bmim_beta_alt_conditional}
\boldsymbol\beta
\mid\zeta=1,\boldsymbol\vartheta,\tau^2,
\underline{\mathbf y}
\sim
N_S(\boldsymbol\mu_1,\tau^2\mathbf V_1).
\end{equation}
Under $\zeta=0$, define
$\mathbf V_0 = (\mathbf Z^T\mathbf Z+\mathbf B_0^{-1})^{-1}$, $\boldsymbol\mu_0 = \mathbf V_0 (\mathbf Z^T\underline{\mathbf y} +\mathbf B_0^{-1}\boldsymbol\beta_0)$.
The corresponding conditional posterior distribution
is
\begin{equation}\label{eq:bmim_beta_null_conditional}
\boldsymbol\beta
\mid\zeta=0,\sigma_0^2,\underline{\mathbf y}
\sim
N_S(\boldsymbol\mu_0,\sigma_0^2\mathbf V_0).
\end{equation} Sampling the regression coefficients conditional
on the retained functional and variance parameters
recovers their joint posterior distribution
without including them in the preceding
model updates. Alternatively, the scalar regression coefficients
may be retained as explicit parameters throughout
posterior sampling. In this case, the joint
density of the response and regression coefficients
is integrated over the model-specific variance
parameters for the functional parameter updates,
followed by conditional variance and coefficient
draws. Both formulations correspond to the same statistical
model and prior specification. We use analytical
integration of the scalar coefficients by default.

\clearpage
\section*{Appendix D: Additional Details of Joint Posterior Inference}
\setcounter{equation}{0}
\renewcommand{\theequation}{D.\arabic{equation}}
\renewcommand{\theHequation}{D.\arabic{equation}}
\setcounter{subsection}{0}
\renewcommand{\thesubsection}{D.\arabic{subsection}}
\renewcommand{\theHsubsection}{D.\arabic{subsection}}
\subsection{Global Functional Association}

Let $\mathfrak A$ denote the Cartesian product of
the admissible interval sets for all functional
predictors. Using the marginal likelihood in
(16) in the main manuscript and the functional
parameter prior defined in Section 5 of the main manuscript,
the integrated alternative-model likelihood is
\begin{equation}\label{eq:bmim_integrated_alternative}
m_{\mathrm{GP}}
(\underline{\mathbf y};\widehat{\mathbf r})\; =
\sum_{\boldsymbol\xi:\,\sum_p\xi_p>0}
\sum_{\mathcal A\in\mathfrak A}
\int_0^\infty\int_0^\infty\; m_1(\underline{\mathbf y}\mid
\boldsymbol\vartheta)
p_{\vartheta}(\boldsymbol\vartheta)
\,\mathrm d d\,\mathrm d g.
\end{equation}
Here, the scalar regression coefficients and GP
signal variance have already been integrated
analytically within
$m_1(\underline{\mathbf y}\mid\boldsymbol\vartheta)$.
By integrating the collapsed posterior in (17) of the main manuscript
and using the normalization of $p_{\vartheta}$, the posterior odds are
$\pi_\zeta m_{\mathrm{GP}}(\underline{\mathbf y};\widehat{\mathbf r})/
\{(1-\pi_\zeta)m_0(\underline{\mathbf y})\}$.
Converting these odds to a probability gives $q_{\mathrm{GP}}$ in
Section 6.1 of the main manuscript.

\subsection{Network-Informed Functional Predictor Selection}

For the conditional inclusion probability defined in Section 6.2,
the Monte Carlo estimator is
\begin{equation}\label{eq:bmim_node_probability_estimators}
\widehat q_p^{\mathrm{GP}}=
\frac{\sum_{m=1}^{M}\zeta^{(m)}\xi_p^{(m)}}
{\sum_{m=1}^{M}\zeta^{(m)}}.
\end{equation}
This estimator is defined when at least one retained sample has
$\zeta^{(m)}=1$. Unconditional frequencies of the node indicators
alone do not measure active predictor inclusion because these
indicators are auxiliary under the global null.

\subsection{Functional Subdomain Inference}

Let $I_{p,j}^{(m)}=\mathbf 1\{s_p^{(m)}\leq j\leq e_p^{(m)}\}$.
For the conditional probabilities defined in Section 6.3, the
Monte Carlo estimators are
\begin{equation}\label{eq:bmim_time_probability_estimators}
\begin{aligned}
\widehat q_{p,j}^{\mathrm{domain}}
&=\frac{\sum_{m=1}^{M}\zeta^{(m)}\xi_p^{(m)}I_{p,j}^{(m)}}
{\sum_{m=1}^{M}\zeta^{(m)}\xi_p^{(m)}},\\
\widehat q_{p,j}^{\mathrm{GP}}
&=\frac{\sum_{m=1}^{M}\zeta^{(m)}\xi_p^{(m)}I_{p,j}^{(m)}}
{\sum_{m=1}^{M}\zeta^{(m)}}.
\end{aligned}
\end{equation}
Each estimator is defined only when its denominator is positive.
The joint node-time estimator in Section 6.3 remains defined even
when either conditional estimator is undefined.

\clearpage
\section*{Appendix E. Theoretical Properties}
\setcounter{equation}{0}
\renewcommand{\theequation}{E.\arabic{equation}}
\renewcommand{\theHequation}{E.\arabic{equation}}
\setcounter{subsection}{0}
\renewcommand{\thesubsection}{E.\arabic{subsection}}
\renewcommand{\theHsubsection}{E.\arabic{subsection}}
\subsection{Asymptotic Framework and Regularity Conditions}
Likelihoods and priors are conditional on the observed functional and scalar designs unless a joint random-design law is explicitly invoked. Theorems E.1--E.3 and E.5 concern the posterior conditional on $\zeta=1$; Theorem E.4 and Corollary E.2 concern the full posterior. Write $P=P_N\to\infty$, $S_{\boldsymbol\xi}=\{p:\xi_p=1\}$, $S^*=S_{\boldsymbol\xi^*}$, and $s^*=|S^*|\ge1$. Let $\Pi_N$ denote the conditional prior or posterior, as indicated by its arguments, and let $P_*$ denote the true sampling law. We use the hierarchical representation of (1) and (6), with $\sigma^2=\tau^2g$, $\mu_i=\boldsymbol z_i^T\boldsymbol\beta+h(\boldsymbol X_{i,\boldsymbol\xi,\boldsymbol A})$, and independent $y_i\sim N(\mu_i,\sigma^2)$ conditional on the latent function. The truth has mean $\boldsymbol\mu^*$ and variance $\sigma_*^2$. Write $\|a\|_N=\|a\|_2/\sqrt N$.

For an admissible interval $A_p=[s_p,e_p]$ of length $\ell_p$, concatenate the vectors $\ell_p^{-1/2}(X_{i,\mathrm{std}}^{(p)}(t_{p,j}):j\in A_p)$ over active predictors to obtain $w_i$. Its dimension is $R=\sum_p\xi_p\ell_p$. By the functional distance and kernel definitions in Section 2, the kernel is exactly $k_d(w,w')=\exp(-\|w-w'\|_2^2/d)$. Let $R^*$ denote the corresponding true dimension and $J_N$ the maximum number of admissible intervals per predictor; $J_N\le L_{\max}T_{\max,N}$, where $T_{\max,N}=\max_p T_p$.

We consider (8) with a symmetric hollow interaction matrix $\boldsymbol\Omega$ and prespecified, possibly heterogeneous weights $r_p$. Put $a_p=r_p/(1-r_p)$, $B_N=\max_p\sum_{j\ne p}|\omega_{pj}|$, and $F(S)=-2\sum_{p\in S,j\notin S}\omega_{pj}$. The nonempty Ising prior is
\[
\pi_N(S)=\frac{e^{F(S)}\prod_{p\in S}a_p}{\sum_{U\ne\varnothing}e^{F(U)}\prod_{p\in U}a_p},\qquad S\ne\varnothing.
\]
All remaining priors are those of the main paper unless explicitly restricted below. E.1--E.5 use sparse external fields; E.6--E.7 treat the actual clipped empirical fields under a separate growth regime.

\paragraph{Regularity conditions.}
\begin{enumerate}[label=(A\arabic*)]
\item Standardized inputs are bounded by a fixed $B_X$; $s^*$ and $L_{\max}$ are bounded by fixed positive integers $s_0,L_0$. The true active intervals are admissible.
\item The true functional mean is $f^*(w_i^*)$, where $f^*$ belongs to the RKHS of $k_{d^*}$ on $[-B_X,B_X]^{R^*}$ for a fixed $d^*>0$, with uniformly bounded RKHS norm.
\item $S$ is fixed, $\|\boldsymbol\beta^*\|_2$ is bounded, $\lambda_{\max}(\boldsymbol Z^T\boldsymbol Z/N)\le C_Z$, and $\sigma_*^2$ is bounded away from zero and infinity. The coefficient prior has fixed mean and positive definite fixed $\mathbf B_0$.
\item For fixed $0<c_r\le C_r<\infty$ and $\kappa>1$, $c_rP_N^{-\kappa}\le r_p\le C_rP_N^{-\kappa}$ uniformly. The weights and interaction matrix do not depend on the response conditional on the design. Assume $B_N\le C_\Omega$ for a fixed constant.
\item $0<c_D\le s_D\le C_DP_N^b$ for fixed $b\ge0$. Define
\[v_N=(\log N)^{R^*+1}+s^*\log P_N+s^*\log(L_{\max}T_{\max,N})+b\log P_N.\]
Assume $v_N=o(N)$.
\item For Theorems E.2--E.3 and E.5, independently truncate and normalize the priors of $d,\tau^2,g$ on fixed compact positive intervals. The $d$ interval contains a nondegenerate subinterval of $[d^*/2,d^*]$. There is a pair $(\tau_*^2,g^*)$ with product $\sigma_*^2$ uniformly separated from the boundaries of the respective intervals.
\item For Theorems E.2--E.3 and E.5, $T_{\max,N}$ is bounded, $(\log N)^{R^*+1}=O(\log P_N)$, and $\log P_N=o(N)$.
\item For Theorem E.3, let $\mathcal F_N$ be the labeled augmented-parameter sieve constructed in E.4, with its constants fixed sufficiently large as specified there. Assume
\[\Delta_N=\inf_{\eta\in\mathcal F_N:\, S^*\not\subseteq S_{\boldsymbol\xi}}\|\boldsymbol\mu-\boldsymbol\mu^*\|_N,\qquad \Delta_N/\widetilde\varepsilon_N\to\infty,\]
with the infimum of the empty set interpreted as infinity.
\item For Theorem E.3, assume $(\kappa-1)\log P_N-C_*v_N^*\to\infty$, where $C_*$ is the constant in Lemma E.4 below and
\[v_N^*=(\log N)^{R^*+1}+s^*\log(L_{\max}T_{\max,N})+b\log P_N+\log N.\]
\item For global inference, $\pi_\zeta\in(0,1)$ is fixed. Under the alternative, with $H_Z$ the orthogonal projector onto $\operatorname{col}(\boldsymbol Z)$, assume $N\delta_{\zeta,N}^2/v_N\to\infty$, where $\delta_{\zeta,N}^2=\|(I-H_Z)\boldsymbol\mu^*\|_N^2$.
\item Under the null, assume (A3)--(A4), bounded grids and interval lengths, and a fixed compact positive support $[\underline d,\overline d]$ for $d$. For fixed integers $k,\bar s\ge1$, assume uniformly over configurations with $1\le|\boldsymbol\xi|\le\bar s$ and admissible active intervals that
\[\lambda_k(Q_Z K_{\boldsymbol\xi,\boldsymbol A}(\overline d)Q_Z)\ge cN,\qquad Q_Z=I-H_Z.\]
For some $0<\gamma<1$, assume $\log P_N=O(N^\gamma)$, $k(1-\gamma)>S+1$, and $N^{(S+1)/2}P_N^{-(\kappa-1)\bar s}\to0$. The original priors on $g,\tau^2$ may be retained.
\item For subdomain recovery, define $\mathcal U_{A,N}$ as the active interval configurations missing at least one index of a true active interval. Assume
\[\inf_{\eta\in\mathcal F_N:\,\boldsymbol\xi=\boldsymbol\xi^*,\,\boldsymbol A_{S^*}\in\mathcal U_{A,N}}\|\boldsymbol\mu-\boldsymbol\mu^*\|_N/\widetilde\varepsilon_N\to\infty.\]
\item For subdomain recovery, subjects' raw functional vectors are iid within each $N$, uniformly bounded, with coordinate variances uniformly bounded away from zero. For every strict extension of the true active intervals, the population-standardized, interval-scaled input vector of dimension $R$ has a density bounded below by a fixed positive constant on a rectangle with side lengths bounded away from zero. Constants are uniform over extensions. Conditions (A1)--(A9) and (A12) are required on design events of probability tending to one, with uniform constants (and the separation ratios diverging in probability). The truth in (A2) is required in the sample-standardized coordinates; this is a separate assumption.
\end{enumerate}
Here $\eta$ denotes the augmented parameter including the latent function, scalar coefficients, and node and interval labels; it does not replace the definition of $\boldsymbol\theta$ in Section 3. Inactive intervals and the auxiliary null variance integrate out. Under (A7), $v_N=O(\log P_N)$. Choose a sufficiently large fixed integer $\bar s\ge s_0$ as in E.4, put $\bar R=L_0\bar s$, and define
\[\widetilde v_N=(\log N)^{\bar R+1}+\bar s\log P_N+\bar s\log J_N,\qquad \widetilde\varepsilon_N=\sqrt{\widetilde v_N/N}.\]

\subsection{Main Theoretical Results}
\paragraph{Theorem E.1 (Posterior dimensionality control).} Under (A1)--(A5), with the original covariance priors, for sufficiently large fixed $M$,
\[\Pi_N\left(|\boldsymbol\xi|\ge\left\lceil Mv_N/\log P_N\right\rceil+1\mid\boldsymbol y,\zeta=1\right)\xrightarrow{P_*}0.\]
\paragraph{Theorem E.2 (Posterior contraction).} Under (A1)--(A7), for sufficiently large fixed $M$,
\[\Pi_N\left(\|\boldsymbol\mu-\boldsymbol\mu^*\|_N+|\tau^2g-\sigma_*^2|>M\widetilde\varepsilon_N\mid\boldsymbol y,\zeta=1\right)\xrightarrow{P_*}0.\]
\paragraph{Theorem E.3 (Functional predictor selection consistency).} Under (A1)--(A9),
\[\Pi_N(\boldsymbol\xi=\boldsymbol\xi^*\mid\boldsymbol y,\zeta=1)\xrightarrow{P_*}1.\]
\paragraph{Corollary E.1.} Under Theorem E.3, $\max_{p\le P_N}|q_p^{\mathrm{GP}}-\xi_p^*|\xrightarrow{P_*}0$. For any fixed $c\in(0,1)$, thresholding $q_p^{\mathrm{GP}}$ at $c$ recovers the true node configuration with probability tending to one.

\paragraph{Theorem E.4 (Global association selection consistency).} With fixed $\pi_\zeta\in(0,1)$, under the true alternative, (A1)--(A5) and (A10) imply $q_{\mathrm{GP}}\to1$ in $P_*$-probability, for either the original covariance priors or the restriction in (A6). Under the true null, (A11) implies $q_{\mathrm{GP}}\to0$ in $P_0$-probability, also if $g,\tau^2$ are restricted as in (A6).
\paragraph{Theorem E.5 (Functional subdomain selection consistency).} Under (A1)--(A9), (A12)--(A13),
\[\Pi_N(\boldsymbol\xi=\boldsymbol\xi^*,\ \boldsymbol A_{S^*}=\boldsymbol A_{S^*}^*\mid\boldsymbol y,\zeta=1)\xrightarrow{P_*}1.\]
Here convergence is under the joint design and response law. The original interval prior is retained.
\paragraph{Corollary E.2 (Joint selection consistency).} Under the alternative, the combined assumptions of Theorems E.3--E.5 (using the same compact covariance priors) imply
\[\Pi_N(\zeta=1,\boldsymbol\xi=\boldsymbol\xi^*,\boldsymbol A_{S^*}=\boldsymbol A_{S^*}^*\mid\boldsymbol y)\xrightarrow{P_*}1.\]
Writing $a_{pj}^*=\xi_p^*\mathbf1\{j\in A_p^*\}$, with zero assigned for inactive predictors, we have uniform convergence of $q_p^{\mathrm{joint}}$ to $\xi_p^*$ and of $q_{p,j}^{\mathrm{joint}}$ to $a_{pj}^*$. Under the null conditions of E.4, both joint probabilities converge uniformly to zero. Fixed thresholds in $(0,1)$ therefore recover the corresponding indicators with probability tending to one.

\paragraph{Remarks.} Theorems E.2 and E.3 concern a restricted covariance-prior version of BFGIM, not the unrestricted implemented priors. Contraction concerns the total conditional mean, not separate identification of the scalar and functional components. Unknown active intervals are integrated over. Theorem E.5 addresses exact active interval recovery under additional assumptions. Condition (A8) permits dependence but rules out insufficiently distinguishable predictors within the sieve. For example, identical predictors with identical admissible intervals may be observationally indistinguishable. Under random designs, the population quantity $E_*\{\operatorname{Var}_*(\mu^*\mid\boldsymbol Z,\boldsymbol X_S)\}$ lower bounds the squared prediction error of any function of the selected inputs and scalar covariates. A uniform population-to-empirical approximation would additionally be needed to use this quantity in place of (A8). No such approximation for sample-standardized inputs is assumed here. The sparse-field results do not require zero network interactions. The empirical fields are treated separately in E.8.

\subsection{Preliminary Lemmas}
\paragraph{Lemma E.1 (Discrete prior bounds).} Under (A4),
\begin{align*}
-\log\pi_N(\boldsymbol\xi^*)&=\{\kappa s^*-(\kappa-1)\}\log P_N+O(s^*+1),\\
\Pi_N(|\boldsymbol\xi|\ge k)&\le C_1 C_2^k P_N^{-(\kappa-1)(k-1)}/k!.
\end{align*}
The true active intervals have conditional prior mass at least $(L_{\max}T_{\max,N})^{-s^*}$.
\begin{proof}
Changing one node changes $F$ by at most $2B_N$, and $|F(S)|\le2B_N|S|$. Since $a_p\asymp P_N^{-\kappa}$, the normalizer is bounded below by the singleton sum $cP_N^{1-\kappa}$ and above by $\prod_p(1+e^{2C_\Omega}a_p)-1\le CP_N^{1-\kappa}$. Taking logarithms gives the true-model mass formula. For $k\ge1$, the tail is bounded by
\[
CP_N^{\kappa-1}\sum_{j\ge k}\frac{(C'P_N^{1-\kappa})^j}{j!}
\le C_1 C_2^k P_N^{-(\kappa-1)(k-1)}/k!.
\]
The last inequality follows from $(k+l)!\ge k!l!$ and summing the exponential series. Each true interval has mass at least $(L_{\max}T_{\max,N})^{-1}$ by the interval prior in Section 3.1; inactive intervals integrate to one.
\end{proof}

\paragraph{Lemma E.2 (Uniform GP concentration).} For $d\in[d^*/2,d^*]$ and $\tau$ in a fixed compact positive interval, the conditional GP prior satisfies
\[\Pr(\|h-f^*\|_\infty\le\epsilon)\ge \exp\{-C(\log(1/\epsilon))^{R^*+1}\}\]
for sufficiently small $\epsilon$, uniformly in these parameters.
\begin{proof}
The spectral density of $k_d$ on $\mathbb R^{R^*}$ is proportional to $d^{R^*/2}\exp(-d\|\lambda\|^2/4)$ with a proportionality constant independent of $d$. Its ratio $m_{d^*}/m_d$ is at most $2^{R^*/2}$ for the specified $d$. The Fourier characterization of the RKHS gives $\|f^*\|_{\mathbb H_d}^2\le 2^{R^*/2}\|f^*\|_{\mathbb H_{d^*}}^2$; on the compact domain this follows by taking the infimum over whole-space extensions. Scaling the covariance by $\tau^2$ divides the squared RKHS norm by $\tau^2$.

For a multi-index $\alpha\in\mathbb N_0^R$, write
\[\psi_{\alpha,d}(w)=e^{-\|w\|^2/d}(2/d)^{|\alpha|/2}w^\alpha/\sqrt{\alpha!}.\]
Expanding the exponential of $2w^Tw'/d$ gives $k_d(w,w')=\sum_\alpha\psi_{\alpha,d}(w)\psi_{\alpha,d}(w')$. Thus $h=\tau\sum_\alpha U_\alpha\psi_{\alpha,d}$ with independent standard normal coefficients. For fixed bounded $R$ and $d$ bounded away from zero, $\|\psi_{\alpha,d}\|_\infty\le B^{|\alpha|}/\sqrt{\alpha!}=:b_\alpha$ for a fixed $B$. The multinomial identity and Cauchy--Schwarz give
\[\sum_{|\alpha|=m}b_\alpha\le B^m\sqrt{\binom{m+R-1}{R-1}R^m/m!}.\]
For every fixed nonnegative integer $j$, factorial decay implies $\sum_{|\alpha|>L}(1+|\alpha|)^j b_\alpha\le C_j e^{-c_jL}$. Indeed the ratio of successive degree bounds tends to zero even after multiplying by $(1+m)^j$. In particular the series converges uniformly almost surely, by finiteness of the expectation of the sum of absolute supremum norms.

Take $L=\lceil C\log(1/\epsilon)\rceil$ sufficiently large. The expected supremum norm of the tail is at most $\epsilon/4$, so its norm is at most $\epsilon/2$ with probability at least $1/2$. The retained part has $M_L=\binom{L+R}{R}$ independent coefficients. If each has absolute value at most $c\epsilon$, the retained norm is at most $\epsilon/2$, because $\bar\tau\sum b_\alpha$ is bounded. Each such coefficient event has probability at least $c'\epsilon$. Independence of the two parts gives centered small-ball probability at least $(c'\epsilon)^{M_L}/2$. Taking logarithms gives the asserted exponent for $R=R^*$. Finally the Gaussian Cameron--Martin shift inequality for a symmetric ball bounds the shifted probability below by the centered probability times $\exp(-\|f^*\|_{\mathbb H_d}^2/(2\tau^2))$. The uniform norm bound completes the proof.
\end{proof}

\paragraph{Lemma E.3 (KL prior concentration).} Let $L_N(\eta)=p_\eta^{(N)}(\boldsymbol y)/p_*^{(N)}(\boldsymbol y)$, $K_N=E_*[-\log L_N]$ and $V_N=\operatorname{Var}_*(\log L_N)$. Under (A1)--(A5), for either original or (A6)-restricted priors, there is a set $\mathcal B_N$ with prior mass at least $e^{-C v_N}$ on which $K_N,V_N\le C v_N$. Conditional on $\boldsymbol\xi^*$ the analogous assertion holds with $v_N^*$ in place of $v_N$.
\begin{proof}
Direct expansion of the Gaussian likelihood gives, with $a=\sigma^2$ and $a_*=\sigma_*^2$,
\begin{align*}
K_N&=\tfrac N2[\log(a/a_*)+a_*/a-1]+\|\boldsymbol\mu-\boldsymbol\mu^*\|_2^2/(2a),\\
V_N&=\tfrac N2(a_*/a-1)^2+(a_*/a^2)\|\boldsymbol\mu-\boldsymbol\mu^*\|_2^2.
\end{align*}
The variance formula uses the zero covariance of centered Gaussian linear and quadratic terms. On a neighborhood where $|a-a_*|\le\epsilon$ and $\|\boldsymbol\mu-\boldsymbol\mu^*\|_N\le C\epsilon$, both expressions are at most $CN\epsilon^2$, by Taylor expansion on a compact positive variance interval.

Select the true nodes and active intervals. Restrict $d$ to a fixed nondegenerate interval in $[d^*/2,d^*]$, inside the support if truncated. The exponential mixture component gives density at least $c/s_D$ on this interval, since $s_D\ge c_D$. Its mass is at least $cP_N^{-b}$. Normalizing after truncation cannot decrease this lower bound. Choose $\tau^2$ in a fixed positive interval and $g$ in a band of width proportional to $\epsilon$ around $a_*/\tau^2$. For the original priors such intervals can be chosen uniformly using the bounds on $a_*$; for truncated priors this follows from the uniform interior condition in (A6). Their joint mass is at least $c\epsilon$, by positive continuous densities. Conditional on these parameters, the Gaussian coefficient prior assigns mass at least $c\epsilon^S$ to $\|\boldsymbol\beta-\boldsymbol\beta^*\|_2\le\epsilon$. The design bound implies $\|\boldsymbol Z(\boldsymbol\beta-\boldsymbol\beta^*)\|_N\le\sqrt{C_Z}\epsilon$. Lemma E.2 supplies the independent conditional GP mass for $\|h-f^*\|_\infty\le\epsilon$. Multiplying these bounds and Lemma E.1 gives negative log mass bounded by
\[C\{(\log(1/\epsilon))^{R^*+1}+s^*\log P_N+s^*\log(L_{\max}T_{\max,N})+b\log P_N+(S+1)\log(1/\epsilon)\}.\]
Set $\epsilon=\sqrt{v_N/N}$. Since $v_N\to\infty$ and $v_N=o(N)$, the bound is $O(v_N)$. For the conditional true-node prior omit the node mass and set $\epsilon=\sqrt{v_N^*/N}$. This proves both claims, with conditional constants independent of $\kappa$ when the remaining priors are independent of it.
\end{proof}

\paragraph{Lemma E.4 (Denominator bounds).} With probability tending to one,
\[\mathcal D_N:=\int L_N\,d\Pi_N\ge e^{-C_{\rm den}v_N},\qquad \mathcal D_N^*:=\int L_N\,d\Pi_N(\cdot\mid\boldsymbol\xi^*)\ge e^{-C_*v_N^*}.\]
\begin{proof}
Normalize the prior on the KL set of Lemma E.3 to obtain $Q_N$. Jensen's inequality gives $\log\mathcal D_N\ge\log\Pi_N(\mathcal B_N)+\int\log L_N\,dQ_N$. The last integral has expectation at least $-Cv_N$ and variance at most $Cv_N$, by Cauchy--Schwarz applied to the covariance of two log likelihood ratios and integration. Chebyshev's inequality bounds the probability that it falls below its expectation by more than $v_N$ by $C/v_N$. The first claim follows; the second uses exactly the same argument with the conditional prior and $v_N^*$. The constant $C_*$ is independent of $\kappa$ under the stated independence of the remaining priors.
\end{proof}

\subsection{Proofs of Posterior Dimensionality Control and Contraction}
\paragraph{Proof of Theorem E.1.}
For any deterministic parameter set $F$, Tonelli's theorem and normalization of the sampling density give $E_*\int_F L_N\,d\Pi_N=\Pi_N(F)$. On the denominator event of Lemma E.4 the posterior mass of $F$ is at most $e^{C_{\rm den}v_N}\int_F L_N\,d\Pi_N$. Therefore for $\delta>0$,
\[P_*\{\Pi_N(F\mid\boldsymbol y,\zeta=1)>\delta\}\le o(1)+\delta^{-1}e^{C_{\rm den}v_N}\Pi_N(F).\]
Take $F=\{|\boldsymbol\xi|\ge k_N\}$ with $k_N=\lceil Mv_N/\log P_N\rceil+1$. Lemma E.1 bounds its log prior mass by $O(1)-(k_N-1)[(\kappa-1)\log P_N-\log C_2]$. For large $N$ the bracket is at least $(\kappa-1)\log P_N/2$. Choosing $M>2(C_{\rm den}+1)/(\kappa-1)$ proves the theorem. If $k_N>P_N$, the event is empty. The same argument applies to the restricted priors with their own denominator constant. \hfill$\square$

\paragraph{Lemma E.5 (Sieve probability and entropy).} Under (A1)--(A7), for any fixed $D>C_{\rm den}$, a labeled sieve $\mathcal F_N$ can be constructed such that $\Pi_N(\mathcal F_N^c)\le e^{-Dv_N}$ and
\[\log\mathcal N(\widetilde\varepsilon_N,\mathcal F_N,\rho_N)\le C\widetilde v_N,\qquad \rho_N(\eta,\eta')=\|\boldsymbol\mu-\boldsymbol\mu'\|_N+|\sigma^2-\sigma'^2|.\]
\begin{proof}
Since $v_N=O(\log P_N)$, choose a fixed $\bar s\ge s_0$ sufficiently large that Lemma E.1 bounds the prior mass of $|\boldsymbol\xi|>\bar s$ by $e^{-(D+1)v_N}/3$ eventually. For each remaining configuration use the series of Lemma E.2 with $R\le\bar R$. Set $u_N=C_u\sqrt{v_N}$ and restrict the coefficients to $|U_\alpha|\le u_N(1+|\alpha|)$. A union bound gives failure probability at most
\[2\sum_{m\ge0}\binom{m+R-1}{R-1}e^{-u_N^2(1+m)^2/2}\le C e^{-u_N^2/2}.\]
The constant is uniform for $R\le\bar R$ because the polynomial degree is bounded. Choose $C_u$ sufficiently large. The function sieve is the image of these coefficient restrictions for all allowed $d,\tau$; its complement has probability no larger than this failure probability. Restrict also $\|\boldsymbol\beta\|_2\le C_\beta\sqrt{v_N}$; the compact variance bounds and fixed-dimensional Gaussian prior give complement probability at most $Ce^{-cC_\beta^2v_N}$ for large $N$. Choosing $C_\beta$ sufficiently large and adding the three bounds gives the stated sieve probability. All constants are fixed before defining (A8).

For entropy, let $\delta=\widetilde\varepsilon_N$ and truncate the GP series at degree $L=\lceil C\log(u_N/\delta)\rceil$. The weighted factorial tail bound of Lemma E.2 makes the approximation error at most $\delta/16$ uniformly. The retained coefficient vector has at most $C(L+1)^{\bar R}$ entries, each bounded by $u_N(1+L)$. A coordinate grid of spacing $c\delta$ approximates the function to error at most $\delta/16$, because $\bar\tau\sum b_\alpha$ is bounded. The log number of grid points is at most $C(L+1)^{\bar R}\log(1+Cu_N(1+L)/\delta)$.

To cover the varying length scale, note that
\[\partial_d\psi_{\alpha,d}=\psi_{\alpha,d}(\|w\|^2/d^2-|\alpha|/(2d)).\]
Its supremum norm is at most $C(1+|\alpha|)b_\alpha$. Consequently the truncated function has derivative in $d$ bounded by $Cu_N\sum(1+|\alpha|)^2b_\alpha\le C'u_N$; its derivative in $\tau$ is bounded by $C'u_N$ as well. Grids of spacing $c\delta/u_N$ in both parameters therefore suffice. The total log function covering number is at most $C[\log(u_N/\delta)]^{\bar R+1}$. Constants can be adjusted for any fixed multiple of the covering radius. Covering centers may be chosen in the sieve by replacing each occupied covering ball by a representative, at a cost of at most doubling the radius.

There are at most $\sum_{s=1}^{\bar s}\binom{P_N}{s}J_N^s\le\bar s(P_NJ_N)^{\bar s}$ active node--interval configurations. Inactive intervals need no covering. The scalar coefficient ball has a Euclidean cover with log size at most $CS\log(1+u_N/\delta)$, and the design bound converts it to an empirical mean cover. The compact interval of $\sigma^2$ has log covering number $O(\log(1/\delta))$. Combining these covers (and allocating fixed fractions of $\delta$ to each) bounds the total log entropy by
\[C\{[\log(u_N/\delta)]^{\bar R+1}+\bar s\log(P_NJ_N)+(S+1)\log(1+u_N/\delta)\}.\]
Since $v_N=O(\widetilde v_N)$, $u_N/\delta=O(\sqrt N)$; also $\widetilde v_N=o(N)$ and $u_N\to\infty$. The expression is $O(\widetilde v_N)$ as required.
\end{proof}

\paragraph{Lemma E.6 (Uniform tests).} For sufficiently large fixed $M$, there is a test $\phi_N$ with $E_*\phi_N\to0$ and
\[\sup_{\eta\in\mathcal F_N:\rho_N(\eta,\eta^*)>M\widetilde\varepsilon_N}E_\eta(1-\phi_N)\le C e^{-cM^2\widetilde v_N}.\]
\begin{proof}
Write $\delta=\widetilde\varepsilon_N$, $r=M\delta/2$, and let $a_{\max}$ bound all variances including the truth. For a center $\mu_1$ with $\|\mu_1-\mu^*\|_N>r$, put $D_1=\mu_1-\mu^*$ and reject when $D_1^T(y-\mu^*)/\|D_1\|_2>\|D_1\|_2/2$. Under the truth the statistic is centered normal with variance $\sigma_*^2$. Under any alternative within empirical distance $r/4$ of the center its mean is at least $3\|D_1\|_2/4$ by Cauchy--Schwarz and its variance is at most $a_{\max}$. Gaussian tails bound both errors by $e^{-Nr^2/(32a_{\max})}$. Cover the mean-separated subset by balls of radius at most $2\delta$, with centers in that subset, using Lemma E.5; for $M\ge16$ these radii are at most $r/4$. The maximum of the center tests has type I error at most $\exp(C\widetilde v_N-cM^2\widetilde v_N)$ and uniform type II error at most $e^{-cM^2\widetilde v_N}$ on the mean-separated subset.

For remaining alternatives with $|\sigma^2-\sigma_*^2|>r$ and $\|\mu-\mu^*\|_N\le r$, reject when $|V-\sigma_*^2|>r/2$, where $V=\|y-\mu^*\|_2^2/N$. Under the truth $NV/\sigma_*^2\sim\chi_N^2$. Under an alternative, with $U\sim N_N(0,I)$ and $D=\mu-\mu^*$,
\[V=\|D\|_N^2+2\sigma D^TU/N+\sigma^2\|U\|_2^2/N.\]
The mean differs from $\sigma_*^2$ by at least $r-r^2\ge3r/4$ eventually. The centered linear term has variance at most $4a_{\max}r^2/N$. The centered quadratic term obeys the chi-square bound $\Pr(|\chi_N^2/N-1|>t)\le2e^{-cN t^2}$ for $0<t<1$, obtained by applying the moment generating function $(1-2u)^{-N/2}$ and its negative-argument counterpart. Applying these bounds at fixed fractions of $r$ gives type II error at most $2e^{-c_1N}+2e^{-c_2Nr^2}$, and the null error is at most $2e^{-c_3Nr^2}$. Since $r\to0$, the maximum of this test and the mean test proves the claim for sufficiently large $M$.
\end{proof}

\paragraph{Proof of Theorem E.2.}
Lemma E.5 and the posterior tail inequality in the proof of Theorem E.1 imply $\Pi_N(\mathcal F_N^c\mid y,\zeta=1)=o_{P_*}(1)$. Let $A_N$ denote the separated set in Theorem E.2. On the denominator event,
\[\Pi_N(A_N\cap\mathcal F_N\mid y,\zeta=1)\le\phi_N+e^{C_{\rm den}v_N}\int_{A_N\cap\mathcal F_N}(1-\phi_N)L_N\,d\Pi_N.\]
The expectation of the integral is at most $Ce^{-cM^2\widetilde v_N}$ by the change-of-measure identity $E_*[(1-\phi_N)L_N(\eta)]=E_\eta(1-\phi_N)$ and Lemma E.6. Because $v_N=O(\widetilde v_N)$, sufficiently large $M$ makes the expectation of the second term tend to zero. Markov's inequality, the vanishing type I error, and Lemma E.4 prove contraction inside the sieve. Adding the posterior mass outside proves the theorem. \hfill$\square$

\subsection{Proof of Functional Predictor Selection Consistency}
\paragraph{Proof of Theorem E.3.}
Partition incorrect configurations into $\mathcal U_N=\{S^*\not\subseteq S_{\boldsymbol\xi}\}$ and $\mathcal O_N=\{S^*\subsetneq S_{\boldsymbol\xi}\}$. By (A8), for any fixed contraction constant $M$, every underfitted parameter in the sieve eventually satisfies $\|\mu-\mu^*\|_N>M\widetilde\varepsilon_N$. Hence its posterior mass is bounded by the sum of the posterior mass outside the sieve and the contraction tail of Theorem E.2, both tending to zero.

For overfitted configurations let $m_{\boldsymbol\xi}(y)=\int p_\eta^{(N)}(y)d\Pi_N(\eta\mid\boldsymbol\xi)$, integrating all active intervals and continuous parameters under the restricted priors. In particular, this is not the unchanged unrestricted inverse-gamma integrated likelihood. Set $D_{\boldsymbol\xi}=m_{\boldsymbol\xi}(y)/p_*^{(N)}(y)$. Each marginal density integrates to one, so $E_*D_{\boldsymbol\xi}=1$. If $J=S_{\boldsymbol\xi}\setminus S^*$ has size $j$, the prior odds are
\[\frac{\pi_N(\boldsymbol\xi)}{\pi_N(\boldsymbol\xi^*)}=e^{F(S^*\cup J)-F(S^*)}\prod_{p\in J}\frac{r_p}{1-r_p}\le(C_3P_N^{-\kappa})^j.\]
Summing over the at most $P_N^j/j!$ possible added sets and then over $j\ge1$ gives aggregate odds at most $\exp(C_3P_N^{-(\kappa-1)})-1=O(P_N^{-(\kappa-1)})$. On the event $E_N^*=\{\mathcal D_N^*\ge e^{-C_*v_N^*}\}$ of Lemma E.4, the posterior probability of overfitting is bounded by
\[e^{C_*v_N^*}\sum_{\boldsymbol\xi\in\mathcal O_N}\frac{\pi_N(\boldsymbol\xi)}{\pi_N(\boldsymbol\xi^*)}D_{\boldsymbol\xi}.\]
The expectation of this upper bound is at most $C\exp\{C_*v_N^*-(\kappa-1)\log P_N\}$, which tends to zero by (A9). Markov's inequality and $P_*((E_N^*)^c)\to0$ exclude overfitting. The two disjoint error classes exhaust all incorrect configurations, proving the theorem. Under (A7), $v_N^*=O(\log P_N)$ and the conditional denominator constant is independent of $\kappa$; thus sufficiently large fixed $\kappa$ suffices for (A9), although (A8) must still hold for the resulting sieve. \hfill$\square$

\paragraph{Proof of Corollary E.1.}
For every $p$, $|q_p^{\mathrm{GP}}-\xi_p^*|=\Pi_N(\xi_p\ne\xi_p^*\mid y,\zeta=1)\le\Pi_N(\boldsymbol\xi\ne\boldsymbol\xi^*\mid y,\zeta=1)$. Taking the maximum and applying Theorem E.3 proves the first assertion. On the event that this maximum is smaller than $\min(c,1-c)$, every thresholded indicator equals its true value. The probability of that event tends to one. \hfill$\square$

\subsection{Proof of Global Association Selection Consistency}
\paragraph{Proof of Theorem E.4, alternative.}
Write $\overline m_1$ for the marginal density integrating all alternative parameters and $m_0$ for the null marginal density. The posterior odds are $\pi_\zeta\overline m_1/\{(1-\pi_\zeta)m_0\}$. Lemma E.4 gives $\overline m_1/p_*^{(N)}\ge e^{-C_{\rm den}v_N}$ with probability tending to one. Put $D=Q_Z\boldsymbol\mu^*$ and $\delta=\|D\|_N$. Under the truth $y=\mu^*+\epsilon^*$, the null residual sum of squares is
\[\mathrm{RSS}_0=\|\epsilon^*\|_2^2+N\delta^2+2D^T\epsilon^*-(\epsilon^*)^TH_Z\epsilon^*.\]
The cross term is $O_{P_*}(\sqrt N\delta)$ by its Gaussian variance, and the last term is $O_{P_*}(1)$ by the fixed rank of $H_Z$. Since $N\delta^2/v_N\to\infty$, $\mathrm{RSS}_0=\|\epsilon^*\|_2^2+N\delta^2(1+o_{P_*}(1))$. A proper prior implies that $m_0$ is bounded by the maximized Gaussian null likelihood $(2\pi e\,\mathrm{RSS}_0/N)^{-N/2}$. Set $U=\|\epsilon^*\|_2^2/(N\sigma_*^2)$ and $a=(\mathrm{RSS}_0-\|\epsilon^*\|_2^2)/(N\sigma_*^2)$. Then
\[\log(m_0/p_*^{(N)})\le \tfrac N2(U-1-\log U)-\tfrac N2\log(1+a/U).\]
The first term is $O_{P_*}(1)$ since $U-1=O_{P_*}(N^{-1/2})$. The RKHS evaluation inequality bounds $\|h^*\|_\infty$ and hence $\delta$. Since $a=\delta^2(1+o_{P_*}(1))/\sigma_*^2$, the second term is at most $-cN\delta^2$ with probability tending to one, after decreasing $c$ to absorb the first term. Thus the log Bayes factor is at least $cN\delta^2-C_{\rm den}v_N\to\infty$ with probability tending to one. This proves the alternative assertion.

\paragraph{Proof of Theorem E.4, null.}
Let $p_0^{*(N)}$ be the true null density and $a_0'= (S+1)/2$. The null prior assigns mass at least $cN^{-a_0'}$ to $\|\beta-\beta^*\|_2\le N^{-1/2}$ and $|\sigma_0^2-\sigma_*^2|\le N^{-1/2}$, by positivity of the normal and inverse-gamma densities on a common compact neighborhood. The Gaussian KL and variance formulas in Lemma E.3 bound both quantities by constants there. Jensen's inequality over the normalized local prior and Chebyshev's inequality therefore give
\[m_0/p_0^{*(N)}\ge N^{-a_0'}\exp\{-O_{P_0}(1)\}.\]
For each sparse active configuration let $V$ contain the first $k$ orthonormal eigenvectors of $Q_ZK(\overline d)Q_Z$. These lie in the residual space by positivity of the selected eigenvalues. The Fourier density comparison gives $K(d)\succeq c_K K(\overline d)$ uniformly on the compact support: the spectral density ratio is at least $(\underline d/\overline d)^{R/2}$, and $R\le L_0\bar s$. Thus $V^TK(d)V\succeq c'NI_k$. Under the null, $\|V^Ty\|_2^2/\sigma_*^2\sim\chi_k^2$. Reject if the maximum of these squared norms over sparse configurations exceeds $t_N=C_t(\log P_N+\log J_N+\log N)$. There are at most $\bar s(P_NJ_N)^{\bar s}$ configurations. The chi-square moment generating function at $1/4$ gives a tail bound $2^{k/2}\exp[-t_N/(4\sigma_*^2)]$. A union bound with sufficiently large $C_t$ yields $E_0\phi_N\to0$.

Under each integrated GP alternative, conditional on covariance parameters, $V^Ty$ is Gaussian with covariance at least $c'N\tau^2 I_k$. Its density is bounded by $(2\pi c'N\tau^2)^{-k/2}$. Multiplying by the volume $\pi^{k/2}t_N^{k/2}/\Gamma(k/2+1)$ gives a probability of acceptance bounded by $C(t_N/N)^{k/2}(\tau^2)^{-k/2}$. Integrating over the original inverse-gamma prior gives the finite moment $\Gamma(a_\tau+k/2)/(r_\tau^{k/2}\Gamma(a_\tau))$; the same moment is bounded under a fixed compact restriction. No bound on $g$ is needed. The integrated type II error is consequently $O((t_N/N)^{k/2})=o(N^{-a_0'})$ by (A11).

Split $\overline m_1/p_0^{*(N)}$ into sparse and large-model contributions $D_s,D_l$. Change of measure gives $E_0[(1-\phi_N)D_s]=o(N^{-a_0'})$. Since $E_0\phi_N\to0$, Markov's inequality yields $D_s=o_{P_0}(N^{-a_0'})$. Lemma E.1 gives $E_0D_l\le C P_N^{-(\kappa-1)\bar s}=o(N^{-a_0'})$, hence the same bound for $D_l$. Dividing by the null denominator proves that the Bayes factor tends to zero and completes E.4. \hfill$\square$

\paragraph{Remark on the spectral assumption.} A sufficient condition is $\lambda_{k+S}(K(\overline d))\ge cN$. The span of the leading $k+S$ eigenvectors intersects the residual space in dimension at least $k$; the min--max principle proves the projected bound. For example, suppose each candidate input configuration has $k+S$ separated centers in a bounded region, with disjoint balls of sufficiently small radius $r$ each containing at least $c_0N$ subjects. Compress $K$ onto the normalized group indicator vectors. After division by $N$, the compressed matrix differs in operator norm by at most $Cr$ from $D G D$, where $G$ is the Gaussian kernel on the centers and $D$ has diagonal entries equal to square roots of group proportions. Strict positive definiteness and compactness give a uniform positive lower eigenvalue of $G$ for separated centers. If $Cr$ is smaller than half this lower bound times $c_0$, Weyl's inequality and the min--max principle yield the required bound. This is a sufficient design condition, not a claim about the observed fMRI data.

\subsection{Proof of Functional Subdomain and Joint Selection Consistency}
\paragraph{Lemma E.7 (Growing kernel eigenvalues).} Under (A13), for each strict extension of dimension $R$, there is a design-dependent orthonormal matrix $V_A$ with $k_N\asymp(\log N/\log\log N)^R$ columns such that $V_A^TK_A(d)V_A\succeq cN^\alpha I_{k_N}$ simultaneously for $d$ in the compact support, with probability tending to one, for a fixed $\alpha>0$.
\begin{proof}
First use the population-standardized inputs $w_i$. At a fixed reference scale $d_0>0$, take the Gaussian features of Lemma E.2 with multi-indices $0\le\alpha_j\le m$. Write $\Phi$ for the resulting $N\times (m+1)^R$ matrix. The omitted feature terms are positive semidefinite, so $K(d_0)\succeq\Phi\Phi^T$. Let $G=E(\Phi_{i,\cdot}^T\Phi_{i,\cdot})$. On the rectangle in (A13), the density and the factor $\exp(-2\|w\|^2/d_0)$ are bounded below. Hence $G\succeq c C_m H_m C_m$, where $C_m$ is diagonal with entries $(2/d_0)^{|\alpha|/2}/\sqrt{\alpha!}$ and $H_m$ is the Lebesgue monomial Gram matrix. The smallest squared diagonal entry is at least $\exp[-C m\log(m+1)]$ since $\alpha!\le(m!)^R$.

For completeness, on $[-1,1]$ the degree-$j$ Legendre polynomial is
\[L_j(x)=2^{-j}\sum_{l=0}^{\lfloor j/2\rfloor}(-1)^l\binom jl\binom{2j-2l}{j}x^{j-2l}.\]
Each coefficient is bounded by $4^j$. Normalizing by $\sqrt{(2j+1)/2}$ and collecting coefficients into a matrix $B_m$ gives $\|B_m\|_{\rm op}\le\|B_m\|_F\le C(m+1)^{3/2}4^m$. For a polynomial with monomial coefficients $b$ and orthonormal Legendre coefficients $a$, $b=B_ma$ and $\|a\|_2^2=\int p^2$. Therefore $\int p^2\ge e^{-Cm}\|b\|_2^2$. On any rectangle side, affine substitution changes the coefficient norm by at most another exponential in $m$ (expand each power by the binomial theorem; translations and inverse side lengths are bounded). The tensor-product Gram matrix has minimum eigenvalue equal to the product of the univariate minima. Bounded $R$ gives $\lambda_{\min}(H_m)\ge e^{-Cm}$ uniformly. Combining the bounds yields $\lambda_{\min}(G)\ge e^{-C_Gm\log(m+1)}$.

Each feature row has squared norm at most one, because the full squared feature sum equals $k_{d_0}(w_i,w_i)=1$. The independent positive semidefinite row outer products thus satisfy the matrix Chernoff lower-tail inequality
\[\Pr\{\lambda_{\min}(\Phi^T\Phi)<N\lambda_{\min}(G)/2\}\le (m+1)^R\exp[-cN\lambda_{\min}(G)].\]
Here we use the standard matrix Chernoff inequality for independent matrices between zero and the identity (Tropp, 2012, User-friendly tail bounds for sums of random matrices, Foundations of Computational Mathematics, 12, 389--434). Take $m=\lfloor c_m\log N/\log\log N\rfloor$ with $c_m$ small enough that $C_Gm\log(m+1)\le\tfrac12\log N$ eventually. Then the failure probability is at most $(m+1)^R e^{-c\sqrt N}$ and $\lambda_{(m+1)^R}(K(d_0))\ge\sqrt N/2$ on the complementary event. There are at most $J_N^{s^*}$ active interval configurations, bounded uniformly, so the bound holds simultaneously by a union bound.

To transfer to sample standardization, the sample means cancel in pairwise differences. The sample-standardized difference equals $D_N(w_i-w_j)$, with diagonal entries $\sigma_j/\widehat\sigma_j$ (population and sample coordinate standard deviations). Hoeffding's inequality for raw first and second moments and a union bound over at most $P_NT_{\max,N}$ coordinates give uniform variance errors $O_P(\sqrt{\log(P_NT_{\max,N})/N})=o_P(1)$. Nondegenerate population variances imply $c_sI\preceq D_N\preceq C_sI$ with probability tending to one, for fixed positive constants. Set $d_0=\overline d/c_s^2$. The anisotropic Fourier density is proportional to $d^{R/2}|D_N|^{-1}\exp[-d\omega^TD_N^{-2}\omega/4]$. Its ratio to the isotropic density at $d_0$ is bounded below by $(\underline d/d_0)^{R/2}C_s^{-R}$ because $dD_N^{-2}\preceq d_0I$. Integrating the Fourier quadratic forms gives $K_A^{\rm sam}(d)\succeq c K_A^{\rm pop}(d_0)$ for every $d$ on the same event. Taking the leading $(m+1)^R$ eigenvectors of the latter matrix proves the claim with $\alpha=1/2$. No independence of sample-standardized rows is used.
\end{proof}

\paragraph{Proof of Theorem E.5.}
Work conditionally on the design on the high-probability events in (A13). By Theorem E.3 the incorrect node mass vanishes. Undercovered intervals with correct nodes inside the sieve have mean error exceeding $M\widetilde\varepsilon_N$ eventually by (A12). Their posterior mass is bounded by the contraction tail and the sieve complement, both vanishing. Dividing by the posterior probability of the true nodes, which tends to one, also gives the conditional undercoverage bound.

For the strict extensions let $m_A$ be the marginal density given the true nodes and active intervals $A$, and $m_{A^*}$ its true-interval counterpart. The compactly truncated length-scale density is bounded below uniformly on its support: on the fixed interval, the original density is between $c/s_D$ and $C/s_D$ for $s_D\ge c_D$ (use the exponential component for the lower bound and bounded gamma densities for the upper bound). Normalization cancels this factor. Conditioning on both nodes and intervals, Lemmas E.2--E.4 therefore give $m_{A^*}/p_*^{(N)}\ge e^{-C_A w_N}$ with probability tending to one, where $w_N=(\log N)^{R^*+1}$. Explicitly, use radius $\sqrt{w_N/N}$, multiply the GP small-ball mass by the local scalar and variance masses of order $\epsilon^{S+1}$ and the fixed length-scale neighborhood mass, and apply Jensen and Chebyshev as in Lemma E.4. No node or interval prior mass enters this bound.

For each strict extension use the matrix $V_A$ of Lemma E.7 and reject when $\|V_A^T(y-\mu^*)\|_2^2>C_t k_N$. Under the truth the statistic divided by $\sigma_*^2$ is chi-square with $k_N$ degrees of freedom. Its exponential moment at $1/4$ bounds the type I error by $e^{-ck_N}$ for sufficiently large $C_t$. Under the integrated alternative given $\beta,d,g,\tau^2$, the projected Gaussian covariance is at least $cN^\alpha\underline\tau^2 I_{k_N}$. Its mean need not vanish: the density bound holds for every mean. Multiplying the maximum density by the volume of the ball of radius $\sqrt{C_t k_N}$, and using $\Gamma(k_N/2+1)\ge(k_N/(2e))^{k_N/2}$, bounds acceptance by $(C/N^\alpha)^{k_N/2}$. This holds uniformly and hence after integrating the remaining priors. The maximum test over the bounded number of extensions has vanishing type I error and the same type II bound for each corresponding extension.

For each extension $R\ge R^*+1$, so $k_N\log N/w_N\gtrsim(\log N)^{R-R^*}/(\log\log N)^R\to\infty$. The original interval prior gives odds $\prod_{p\in S^*}(T_p-\ell_p^*+1)/(T_p-\ell_p+1)$, uniformly bounded. On the true-interval denominator event, the conditional posterior mass of strict extensions is bounded by the maximum test plus
\[e^{C_Aw_N}(1-\phi_N)\sum_{A\text{ strict extension}}\frac{p(A)}{p(A^*)}\frac{m_A(y)}{p_*^{(N)}(y)}.\]
Change of measure bounds the expectation of the latter expression by a bounded sum of terms $C\exp[C_Aw_N-(k_N/2)(\alpha\log N-\log C)]$, each tending to zero. Markov's inequality proves exclusion of strict extensions. Every incorrect interval configuration either undercovers a true interval or is a strict extension of the full true configuration. Combining both exclusions and the node result proves E.5 conditionally on the good designs; uniform bounds and the vanishing probability of bad designs give the joint-law conclusion. \hfill$\square$

\paragraph{Proof of Corollary E.2.} The probability of the correct joint event equals the global alternative probability times the conditional probability in E.5. Both tend to one under the combined assumptions. On this event all joint node and node--time indicators equal their true values. Thus each absolute posterior probability error is bounded by the posterior probability of the complement of the correct joint event, uniformly over indices. Under the null all joint inclusion probabilities are bounded by $q_{\mathrm{GP}}$, which tends to zero by E.4. Fixed-threshold recovery follows by bounding the maximum error by the smaller of the threshold and one minus the threshold. \hfill$\square$

\paragraph{Scope.} The results do not imply recovery of inactive intervals. Exact redundancy can make distinct active intervals have identical normalized distances and identical marginal likelihoods; the original interval prior alone does not resolve this. The full-dimensional and signal-separation assumptions exclude relevant forms of such nonidentifiability. The spectral assumptions and signal separation are not verified for the simulation or application designs. Global null consistency for unrestricted $d$ remains open. The empirical-field extension follows in E.8.

\subsection{Extension to Response-Dependent VB Ising Priors}
\paragraph{Separate asymptotic framework.} In this subsection $P=P_N$ may be fixed or grow. Retain the actual clipped VB weights $\delta\le\widehat r_p(y)\le1-\delta$ for fixed $0<\delta<1/2$. Allow symmetric hollow interactions, possibly response dependent, with a deterministic row-sum bound $B_N$. Assume
\[
 P_N(1+B_N)=o(\log N).
\]
The global prior probability is fixed in $(0,1)$, and conditional priors other than the node weights are response independent given the design. Retain (A1)--(A3), bounded grids, the compact priors of (A6), and $s_D\ge c_D$ under the alternative. Do not impose (A4), (A7), or the sparse-field separation assumptions in this subsection. Put $w_N=(\log N)^{R^*+1}$, $\epsilon_N=\sqrt{w_N/N}$. Assume $R^*$ is fixed and positive under the alternative. For the random-design results assume independent identically distributed subjects within each $N$, uniformly bounded raw functional coordinates and coordinate variances bounded away from zero. For every candidate with $R>R^*$ require a subset of $R^*+1$ coordinates whose population-standardized, interval-scaled vector has a density uniformly bounded below on a rectangle with uniformly positive side lengths. Under the null require instead that every nonempty configuration has at least one coordinate with such a univariate density. All design-dependent conditions are required on events of probability tending to one, with uniform constants. For contraction assume the RKHS condition (A2) in sample-standardized coordinates, or the sufficient transformation condition proved below.

\paragraph{Theorem E.6 (Effective dimensionality control and contraction under empirical Ising priors).} Under the alternative and the preceding conditions,
\[
\widehat\Pi_N(R>R^*\mid y,\zeta=1)\to0,
\qquad
\widehat\Pi_N(\rho_N(\eta,\eta^*)>M\epsilon_N\mid y,\zeta=1)\to0
\]
in true probability for sufficiently large fixed $M$. The first assertion also permits the original priors on $g,\tau^2$ if the local prior mass condition holds.

\paragraph{Theorem E.7 (Joint selection under empirical Ising priors).} Under E.6, suppose $N\delta_{\zeta,N}^2/w_N\to\infty$ and, on the restricted labeled sieve $\mathcal F_N^*$ constructed below,
\[
\inf_{\eta\in\mathcal F_N^*:\,\mathcal T^*\not\subseteq\mathcal T(\eta)}
\|\mu-\mu^*\|_N/\epsilon_N\to\infty,
\]
where $\mathcal T(\eta)=\{(p,j):\xi_p=1,j\in A_p\}$. Then the empirical posterior probability of the correct joint global, node and active-interval configuration tends to one. Under the true null, the null regularity conditions in (A3), the empirical-field growth and clipping conditions above, compact $d$, and the univariate density condition imply $\widehat\Pi_N(\zeta=0\mid y)\to1$. The original priors on $g,\tau^2$ are allowed for this null assertion. The uniform inclusion-probability conclusions of Corollary E.2 hold in this framework as well.

\paragraph{Proof: deterministic prior comparison.} Let $\pi^{\rm ref}$ be uniform over nonempty node sets, with identical conditional priors. Set $a_N=P_N[2B_N+\log((1-\delta)/\delta)]$. Single-node changes in the Ising log weight have absolute value at most $a_N/P_N$. Hence the ratio of any two node probabilities is between $e^{-a_N}$ and $e^{a_N}$. Averaging over the reference configurations yields
\[
 e^{-a_N}\pi^{\rm ref}(S)\le\widehat\pi_N(S;y)\le e^{a_N}\pi^{\rm ref}(S).
\]
These inequalities are pointwise in $y$. For any nonnegative measurable $f$, conditional on the design, Tonelli's theorem gives
\[
 E_*\int f(y,\eta)L_N(\eta)d\widehat\Pi_N(\eta;y)
 \le e^{a_N}\int E_\eta f(y,\eta)d\Pi_N^{\rm ref}(\eta).
\]
Here $L_N=p_\eta/p_*$; the equality underlying this inequality is applied only to the response-independent reference prior. In particular, no consistency of the VB algorithm is needed. The true configuration has empirical prior mass at least $e^{-a_N}/(2^{P_N}-1)$ times its fixed positive active-interval mass. By the conditional small-ball and denominator proofs of E.3--E.4 (lemmas), with compact $d$ normalization as in E.7 (subsection), the true-configuration marginal ratio is at least $e^{-Cw_N}$ with probability tending to one. Thus the full conditional alternative denominator is at least $e^{-C_Dw_N}$ with probability tending to one, since $a_N+P_N=o(\log N)$.

\paragraph{RKHS compatibility with sample standardization.} On the standardization event in Lemma E.7 write $w^{\rm sam}=D_Nw^{\rm pop}+b_N$, with singular values of $D_N$ between $c_s,C_s$. If the population truth is in the RKHS at $d^*$, its composition with the inverse affine map is in the transformed RKHS with the same norm. Its stationary kernel has spectral density proportional to $(d^*)^{R^*/2}|D_N|\exp(-d^*\omega^TD_N^2\omega/4)$. For a fixed positive interval of candidate $d$ below $d^*c_s^2$, this density is bounded by a constant times the isotropic density at $d$. The Fourier RKHS norm formula therefore bounds the transformed norm uniformly. For an RKHS defined on a compact domain, use its minimum-norm extension to the ambient RKHS before transforming. If the compact prior contains such an interval, the local mass proof applies uniformly. This is an alternative sufficient condition to assuming (A2) directly in sample coordinates.

\paragraph{Uniform spectral bound for increasing candidate dimension.} For any candidate with $R>R^*$ choose $r=R^*+1$ coordinates $u$ as above, and denote the remaining coordinates by $v$. At the fixed reference scale $d_0=\overline d/c_s^2$, the Gaussian series restricted to multi-indices zero on $v$ gives
\[
 K_{(u,v)}^{\rm pop}(d_0)\succeq D_vK_u^{\rm pop}(d_0)D_v,
 \quad D_v=\operatorname{diag}(e^{-\|v_i\|^2/d_0}).
\]
Since $\|v_i\|^2\le CP_N$, the minimum diagonal entry is at least $e^{-CP_N}$. The min--max principle (or the singular values of $D_v K_u^{1/2}$) bounds the $k$th eigenvalue below by $e^{-2CP_N}\lambda_k(K_u)$. The proof of Lemma E.7 at fixed dimension $r$ gives $k_N=(m_N+1)^r$, $m_N=\lfloor c_m\log N/\log\log N\rfloor$, and $\lambda_{k_N}(K_u)\ge cN^\alpha$ with failure probability at most $k_N\exp(-c'N^\alpha)$. There are at most $(T_0P_NL_0)^r$ coordinate and interval-length scaling choices. A union bound proves simultaneous validity. Bounded raw coordinates and nondegenerate variances give the simultaneous standardization event by Hoeffding bounds on first and second moments and a union bound over $T_0P_N$ coordinates. The Fourier density comparison in Lemma E.7 now has factor at least $e^{-CR}\ge e^{-C'P_N}$. Consequently, simultaneously for every candidate and every allowed $d$,
\[
 K^{\rm sam}(d)\succeq e^{-CP_N}K^{\rm pop}(d_0).
\]
Taking the leading eigenvectors of the full population reference matrix provides a common subspace with covariance eigenvalues at least $cN^{\alpha_0}$ for any fixed $0<\alpha_0<\alpha$, eventually, since $P_N=o(\log N)$. This argument does not apply concentration inequalities to dependent sample-standardized rows.

\paragraph{Proof of effective dimensionality control.} For each excessive configuration use the preceding $k_N$-dimensional subspace $V$ and reject when $\|V^T(y-\mu^*)\|^2>C_tk_N$. Under the truth the statistic divided by $\sigma_*^2$ is chi-square; the maximum test has type I error at most $(1+J_0)^{P_N}e^{-ck_N}=o(1)$. Under the integrated candidate model the projected covariance is at least $c\tau^2N^{\alpha_0}I$. The maximum Gaussian density times the ball volume bounds acceptance by $(C/N^{\alpha_0})^{k_N/2}(\tau^2)^{-k_N/2}$, regardless of its mean. For the original inverse-gamma prior the inverse moment equals $\Gamma(a_\tau+k_N/2)/(r_\tau^{k_N/2}\Gamma(a_\tau))$; its logarithm is $O(k_N\log k_N)=o(k_N\log N)$. The same bound is immediate for compact amplitude. Thus integrated acceptance is at most $e^{-ck_N\log N}$. On the true denominator event the tested posterior numerator has expectation bounded by $\exp(C_Dw_N+a_N-ck_N\log N)$ using deterministic prior domination and change of measure. This tends to zero since $k_N\log N/w_N\gtrsim\log N/(\log\log N)^{R^*+1}\to\infty$. Markov's inequality proves the first assertion of E.6. All bounds hold on the good design event; its complement has vanishing probability.

\paragraph{Proof of contraction.} Restrict to $R\le R^*$, hence at most $\lfloor R^*/\ell_{\min}\rfloor$ active nodes. Construct $\mathcal F_N^*$ by the coefficient and scalar coefficient bounds of Lemma E.5 with $u_N=C_u\sqrt{w_N}$ and $\bar R=R^*$. Conditional on each restricted configuration the complement probability is at most $e^{-Dw_N}$ for arbitrarily large fixed $D$, by the Gaussian tail series and compact variance bounds in that lemma. The reference prior mass of the restricted complement obeys the same bound by averaging. The coefficient truncation and grids of Lemma E.5 give entropy at radius $\epsilon_N$ at most $Cw_N$: the function contribution is $O((\log N)^{R^*+1})$, scalar and variance contributions $O(\log N)$, and the configuration contribution $O(\log P_N)$ (or a constant for fixed $P$). The expected posterior numerator outside the sieve but with $R\le R^*$, multiplied by the denominator bound, is at most $\exp(C_Dw_N+a_N-Dw_N)=o(1)$ for large $D$. Together with dimensionality control this proves posterior sieve concentration. Apply the mean and variance tests of Lemma E.6 with $\delta=\epsilon_N$, whose type I error vanishes and whose uniform type II error on the separated sieve is at most $Ce^{-cM^2w_N}$. Prior domination gives a tested posterior bound in expectation of $C\exp(C_Dw_N+a_N-cM^2w_N)$, tending to zero for large fixed $M$. Markov's inequality and the sieve complement prove E.6.

\paragraph{Proof of E.7 under the alternative.} Any incorrect active configuration with $R\le R^*$ omits a true coordinate, since equal selected coordinate sets uniquely determine the active nodes and contiguous intervals. The separation assumption, contraction, and sieve concentration exclude these configurations; dimensionality control excludes the rest. For global inference the alternative denominator bound above and the maximized null likelihood argument of E.4 give $\log\widehat{\rm BF}_{10}\ge cN\delta_{\zeta,N}^2-C_Dw_N$ with probability tending to one. Thus the global alternative probability tends to one. Multiplication by the conditional correct-configuration probability proves joint recovery.

\paragraph{Proof of E.7 under the null.} Use the univariate subset spectral argument with fixed feature degree large enough to yield $k+S$ eigenvalues, for any fixed integer $k>S+1$. The population Gram lower bound is then a positive constant and its empirical counterpart holds simultaneously with probability tending to one. The subset and standardization comparisons above give $\lambda_{k+S}(K^{\rm sam}(d))\ge cNe^{-CP_N}$ on a common reference subspace, uniformly in $d$. More precisely the full reference matrix dominates its subset compression as above; projecting the full reference matrix by $Q_Z$ loses at most $S$ eigenvalues by the min--max principle. Its leading $k$ projected eigenvectors therefore give a common testing subspace orthogonal to $Z$ with covariance lower bound $c\tau^2Ne^{-CP_N}I_k$. Reject when the maximum of the squared projected response norms exceeds $C_t(\log N+P_N)$. The chi-square exponential moment and the configuration count give vanishing type I error. The Gaussian ball bound and the finite fixed inverse-gamma inverse moment give integrated type II error $N^{-k/2+o(1)}$. Prior domination contributes $e^{a_N}=N^{o(1)}$. Hence the empirical alternative marginal ratio is $o_{P_0}(N^{-(S+1)/2})$ by Markov's inequality on the acceptance event. The null marginal lower bound in E.4 is $N^{-(S+1)/2}e^{-O_{P_0}(1)}$. Their ratio tends to zero, proving the null assertion. The joint inclusion-probability conclusions follow from the indicator argument in Corollary E.2. \hfill$\square$

\paragraph{Remark} For Theorems E.1--E.5, we assume uniformly bounded
interaction row sums to preserve the stated prior tail
exponents. If $B_N=o(\log P_N)$, the same normalizing
constant and prior odds arguments introduce additional
terms of order $O(B_N(s^*+1))$ in the log prior mass
of the true configuration and $O(B_N k)$ in the log
prior tail bound. The aggregate prior odds for
overfitted configurations become
$P_N^{-(\kappa-1)+o(1)}$.
Accordingly, the sufficient conditions for selection
consistency and posterior tail control require
appropriate adjustments.

Theorems E.6--E.7 accommodate response-dependent
VB-informed Ising external fields without sparsity
calibration under a separate, slowly growing-dimensional
regime and additional design and signal-separation
conditions. Exact selection consistency generally
requires identifiability and is not guaranteed under
perfect redundancy among functional predictors.
Extending the selection consistency results to
unrestricted length-scale priors and establishing
posterior contraction under unrestricted covariance
hyperpriors remain topics for future investigation.

\clearpage
\section*{Appendix F: Detailed Computational Complexity}
\setcounter{equation}{0}
\renewcommand{\theequation}{F.\arabic{equation}}
\renewcommand{\theHequation}{F.\arabic{equation}}
\setcounter{subsection}{0}
\renewcommand{\thesubsection}{F.\arabic{subsection}}
\renewcommand{\theHsubsection}{F.\arabic{subsection}}
\setcounter{algorithm}{0}
\renewcommand{\thealgorithm}{S\arabic{algorithm}}

\subsection{Computational Complexity}

Let $N$ denote the number of subjects, $P$ the
number of functional predictors, and $T_p$ the
number of observed measurements for predictor $p$.
Define
$T_{\mathrm{tot}}=\sum_{p=1}^{P}T_p.$

The construction of the full-domain functional
distance matrices requires
$O(N^2T_{\mathrm{tot}})$ operations.
These matrices are used to determine the fixed
distance scale $s_D$ before posterior sampling. 

During posterior sampling, the calculation of
a predictor-specific distance matrix over an
interval of length $\ell_p$ requires
$O(N^2\ell_p)$ operations. By maintaining the current predictor-specific
distance matrices, the total selected distance
matrix can be updated in $O(N^2)$ operations
following a single node or interval proposal,
rather than reconstructing distances for all
selected predictors. However, each change to the functional
configuration generally changes the Gaussian
process covariance matrix. Evaluating the
corresponding marginal likelihood using dense
Cholesky factorization therefore requires
$O(N^3)$ operations.

The current implementation evaluates the
dense Ising quadratic form when comparing
node-selection configurations. Each such
evaluation requires $O(P^2)$ operations.

Let $U$ denote the number of interval-only
update attempts per MCMC iteration, and let
$C_{dg}$ denote the number of covariance
likelihood evaluations required by the
length-scale and nugget updates. Since every functional predictor is visited
once for a joint node--interval proposal,
a conservative per-iteration computational
bound is
\begin{equation}\label{eq:supp_complexity}
O\big\{
(P+U+C_{dg}+1)N^3\; +(P+U)N^2L_{\max}
+P^3
\big\}.
\end{equation}

The first term includes the likelihood
evaluations for functional selection,
covariance parameter updates, global
association assessment, and variance
sampling.

The second term accounts for constructing
candidate predictor-specific distance
matrices and maintaining the selected
distance matrix.

The final term accounts for the dense
Ising prior evaluations across the
$P$ node-selection proposals.

When scalar regression coefficients are
integrated analytically, the matrix
$\mathbf B_Z=\mathbf Z\mathbf B_0\mathbf Z^T$
is computed before posterior sampling.
The subsequent marginal likelihood evaluations
continue to involve $N\times N$ covariance
matrices.

Consequently, analytical integration of the
scalar regression coefficients does not
increase the asymptotic cost of each dense
Gaussian process likelihood evaluation. Optional Gaussian conditional sampling of
the scalar regression coefficients requires
additional matrix calculations. For $S\leq N$,
these calculations have an upper bound of
$O(N^3)$ operations per posterior sample.

The number of admissible intervals for
functional predictor $p$ is
$\sum_{\ell\in\mathcal L_p}(T_p-\ell+1).$

Restricting the maximum interval length
reduces both the number of admissible
intervals and the cost of constructing
individual functional distance matrices. It does not, however, change the dimension
of the Gaussian process covariance matrix
or eliminate the cubic computational cost
of its dense factorization.

\clearpage
\section*{Appendix G: Detailed Simulation Settings}
\setcounter{equation}{0}
\renewcommand{\theequation}{G.\arabic{equation}}
\renewcommand{\theHequation}{G.\arabic{equation}}
\setcounter{subsection}{0}
\renewcommand{\thesubsection}{G.\arabic{subsection}}
\renewcommand{\theHsubsection}{G.\arabic{subsection}}
\subsection{Competing methods}
Lasso uses an $L_1$ penalty, whereas Fused Lasso
additionally penalizes differences between adjacent
coefficients. The FPCA-based GP uses a separable
Gaussian correlation kernel on the retained scores,
with hyperparameters estimated by marginal
likelihood. The FLM represents functional
trajectories through basis expansions and fits
a linear regression model to the corresponding
basis coefficients.

\subsection{Evaluation measures}
Let $\mathrm{TP}$, $\mathrm{FP}$, $\mathrm{TN}$,
and $\mathrm{FN}$ denote the numbers of true
positive, false positive, true negative, and
false negative selections, respectively.
The performance measures are defined as
$\mathrm{TPR} = \frac{\mathrm{TP}} {\mathrm{TP}+\mathrm{FN}}$, $\mathrm{FPR} = \frac{\mathrm{FP}} {\mathrm{FP}+\mathrm{TN}}$, $\mathrm{PPV} = \frac{\mathrm{TP}} {\mathrm{TP}+\mathrm{FP}}$, $F_1 = \frac{2\mathrm{TP}} {2\mathrm{TP}+\mathrm{FP}+\mathrm{FN}}$, $\mathrm{IoU} = \frac{\mathrm{TP}} {\mathrm{TP}+\mathrm{FP}+\mathrm{FN}}$.

For functional predictor selection, these counts
are calculated over the $P$ candidate predictors.
For functional subdomain selection, the counts
are calculated over all $PT$ predictor--observation
point combinations, including observation points
belonging to irrelevant functional predictors. The selection performance measures are calculated
separately for each alternative ($H_1$) simulation replicate
and subsequently averaged across replicates.
When the estimated informative set is empty,
PPV is undefined and the corresponding replicate
is excluded from the PPV average. In contrast,
$F_1$ and IoU are assigned zero when the true
informative set is nonempty but the estimated
informative set is empty.

\subsection{Functional predictor generation}
The functional predictor generation mechanism
is designed to induce similarity among the
trajectories of functional predictors belonging
to the same relevant network. Let
$\mathbf x_{j,\mathrm{prot}}(t) = \left( x_{j,\mathrm{prot}}^{(1)}(t), \ldots, x_{j,\mathrm{prot}}^{(P)}(t) \right)^T$
denote the $P$-dimensional vector of functional
prototype values at time $t$, where
$j\in\{1,2\}$ indexes the prototype rather
than a subject. Dependence among functional predictors is induced
through a randomly generated symmetric
dissimilarity matrix
$\mathbf D=(D_{pq})_{p,q=1}^{P}$.
For $p<q$, the entries are independently
generated as
\[
D_{pq}
\sim
\begin{cases}
\mathrm{Gamma}(4.5,3.5),
&
p,q\in\mathcal C,
\\
N(4.5,1.5^2),
&
\text{otherwise},
\end{cases}
\]
where the Gamma distribution is parameterized
by its shape and rate, and $\mathcal C$ denotes
the three designated functional predictors.
The remaining entries satisfy
$D_{qp}=D_{pq}$ and $D_{pp}=0$. Under the alternative hypothesis, $\mathcal C$
corresponds to the true active predictor set.
Under the null hypothesis, the designated
predictors do not contribute to the response. An initial covariance matrix is constructed as
\begin{equation}\label{eq:mod26}
\widetilde C_{pq}
=
\tau
\exp\left\{
-\frac{D_{pq}-\overline D}{2s_D}
\right\},
\end{equation}
where $\overline D$ and $s_D$ denote the
mean and standard deviation, respectively,
of the entries in $\mathbf D$, and $\tau$
controls the magnitude of the prototype
variability.

Because the randomly generated dissimilarities
do not necessarily yield a positive-definite
covariance matrix, the corresponding correlation
matrix is regularized when necessary.

Let
$\mathbf S = \operatorname{diag} \left( \sqrt{\widetilde C_{11}}, \ldots, \sqrt{\widetilde C_{PP}} \right)$
and
$\widetilde{\mathbf R} = \mathbf S^{-1} \widetilde{\mathbf C} \mathbf S^{-1}.$

When the smallest eigenvalue of
$\widetilde{\mathbf R}$ is below
$\delta=10^{-6}$, we construct
$\mathbf R = \alpha\widetilde{\mathbf R} + (1-\alpha)\mathbf I_P$, $\alpha = \frac{1-\delta} {1-\lambda_{\min}(\widetilde{\mathbf R})}$.
Otherwise, we retain
$\mathbf R=\widetilde{\mathbf R}$.

The resulting covariance matrix is
$\mathbf C_P=\mathbf S\mathbf R\mathbf S.$

This regularization preserves the marginal
variances and the ordering of the pairwise
correlations within each generated covariance
matrix, while ensuring positive definiteness.

For the core functional blocks, the prototype
values are generated according to
$\mathbf x_{j,\mathrm{prot}}(t) \sim \mathrm{MVN}(\mathbf 0,\mathbf C_P),$
independently across prototype observation
points conditional on $\mathbf C_P$,
with $\tau=4$.

Each functional trajectory consists of five
concatenated blocks of 20 observation points:
a preliminary block, two core blocks, and
two appended blocks following the respective
core blocks. The preliminary and appended prototype blocks
are constructed using additional correlated
Gaussian draws, with their boundary values
linked to the adjacent core prototype blocks. Under the alternative hypothesis, the two
core blocks of the three active functional
predictors exhibit prototype-dependent variation.
Subject-specific prototype membership is
determined by a Bernoulli$(0.5)$ draw,
apart from the two subjects used to anchor
the prototypes. The remaining functional
predictors use a common reference prototype. For subjects assigned to the alternative
prototype, deviations from the reference
trajectory in the active predictors extend
into the appended blocks through geometrically
decaying adjustments. Subject-specific Gaussian perturbations with
variance $0.25$ are added to the generated
trajectories, apart from the reference values
used to construct the prototypes.
Each complete trajectory also includes
a subject- and predictor-specific Gaussian
random intercept with variance one.
Under the alternative hypothesis, the random
intercept means may differ between prototype
groups for the active predictors. Under the null hypothesis, the functional
trajectories are constructed around the common
reference prototypes without the alternative-specific
prototype effects. Although the active predictors may exhibit
structured variation outside their informative
subdomains, only observation points within
the informative subdomains enter the
response-generating functions.

\subsection{Signal-to-noise ratio calibration}
To facilitate comparison between the two
simulation settings and predictor dimensionalities,
we calibrate the response-generating functions
to a common target signal-to-noise ratio (SNR).

Let
$f_1(\mathbf u_i) = \sum_{k=1}^{3}u_{ik}$
and
$f_2(\mathbf u_i) = h(z_{i1},z_{i2},z_{i3})$
denote the unscaled functional signals in
Cases 1 and 2, respectively.

For each predictor dimensionality, we generate
30 independent pilot datasets, which are
excluded from the subsequent performance
evaluation.

The centering and scaling constants for the
nonlinear functional projections are estimated
by pooling the corresponding projections
across the pilot datasets.

Let
$\widehat V_{c,P} = \frac{1}{30} \sum_{r=1}^{30} \widehat{\operatorname{Var}}_i \left\{ f_c(\mathbf u_{ri}) \right\}$
denote the average within-replicate signal
variance for simulation setting
$c\in\{1,2\}$ and predictor dimensionality $P$.

The corresponding signal amplitude is defined as
\begin{equation}\label{eq:snr_calibration}
a_{c,P}
=
\sqrt{\frac{4}{\widehat V_{c,P}}}.
\end{equation}

Since the response-noise variance is one,
this construction yields a pilot-calibrated
signal-to-noise ratio of
$\widehat{\mathrm{SNR}}_{c,P} = \frac{a_{c,P}^{2}\widehat V_{c,P}} {\operatorname{Var}(\epsilon_i)} = 4$
for both simulation settings and both
predictor dimensionalities.

The signal amplitudes and the functional
projection standardization constants are
subsequently held fixed throughout all
simulation replicates. Consequently, the
realized signal-to-noise ratio may vary
across individual replicates.

\subsection{Implementation of competing methods}
All competing methods are fitted to the same
simulated datasets used for BFGIM.

Lasso is applied jointly to the discretized
functional predictors, with its penalty parameter
selected by ten-fold cross-validation.
Functional observation points with nonzero
estimated regression coefficients are selected.
A functional predictor is selected if at
least one of its observation points is selected.

Fused Lasso is applied separately to each
functional predictor using penalties
$\lambda_1=0.1$ and $\lambda_2=1$.
Observation points are selected when the
absolute magnitude of their estimated
regression coefficients exceeds $0.005$.

For both Lasso and Fused Lasso, functional
predictor selection is determined by whether
at least one observation point belonging to
the corresponding predictor is selected.

The FPCA-GP method obtains functional principal
component scores separately for each functional
predictor using the dense-data FPCA implementation
in the \texttt{fdapace} package and its default
component-retention criterion. The resulting
scores are concatenated, normalized, and used
as inputs to a GP regression model.

The GP correlation hyperparameters and
nugget parameter are estimated by marginal
likelihood. Functional predictor selection builds on the automatic
relevance determination (ARD) properties of the RBF kernel
(Neal, 1996; see the references in the main manuscript) through the separable
Gaussian correlation function; a functional predictor is determined to be selected when
at least one of its retained principal components has
an estimated length-scale parameter below a
prespecified threshold of 8. Since the FPCA-GP procedure does not directly
identify informative functional observation
points, functional subdomain selection
performance is not reported for this method.

For the FLM, each functional predictor is
represented using 13 B-spline basis functions.
A linear regression model is subsequently
fitted to the concatenated basis coefficients.
Functional predictors are selected according
to coefficient-wise significance assessments
at the $0.05$ threshold, and informative
subdomains are estimated using a prespecified
mapping from significant basis coefficients
to functional observation intervals.

For $P=30$, the unrestricted regression
contains 390 functional basis coefficients,
in addition to the intercept, while only
200 subjects are available. The individual
regression coefficients are therefore not
jointly identifiable using ordinary least
squares. Consequently, results for FLM-BS(13)
are reported only for $P=10$.

Global functional association assessment
is reported for BFGIM only, since the competing
selection procedures do not implement a
directly comparable global association
decision rule.

\clearpage
\section*{Appendix H: Additional Details of the ABIDE Application}
\setcounter{equation}{0}
\renewcommand{\theequation}{H.\arabic{equation}}
\renewcommand{\theHequation}{H.\arabic{equation}}
\setcounter{subsection}{0}
\renewcommand{\thesubsection}{H.\arabic{subsection}}
\renewcommand{\theHsubsection}{H.\arabic{subsection}}
\subsection{Network interaction specification}
The normalization in Section 9 gives each region total interaction
weight $\lambda$ for networks with at least two regions and disjoint
memberships. Thus, larger networks do not automatically exert stronger
cumulative prior interactions.

\subsection{Network-level posterior inclusion probability}
For network $g$, let $G_g$ be the set of regions defined in Section 9
of the main manuscript. Given $M$ retained posterior samples, the
joint posterior probability of global functional association and inclusion
of at least one region in that network is estimated as
\[
\widehat q_g = \frac{1}{M} \sum_{m=1}^{M} \zeta^{(m)} \mathbb{I} \left( \sum_{p\in G_g}\xi_p^{(m)}>0 \right).
\]

\subsection{Detailed regional selection results}
The distributed Default Mode selections encompass bilateral temporal,
parietal, prefrontal, and posterior cingulate/precuneus-related areas.
Visual selections include nine left-hemisphere and eight right-hemisphere
regions, and Limbic selections include bilateral orbitofrontal and
temporal pole regions.
Regional selection counts and posterior inclusion probabilities are
reported in Table 2 and Section 9 of the main manuscript.

\end{document}